\documentclass[11pt]{article}
\usepackage[T1]{fontenc}
\usepackage{lmodern}
\usepackage[margin=1in]{geometry}
\usepackage{amsmath,amssymb,amsthm}
\usepackage{graphicx}
\graphicspath{{Figures/}}
\usepackage{booktabs}
\usepackage{subcaption}
\usepackage{hyperref}
\usepackage{cleveref}
\usepackage{multirow}
\usepackage{xcolor}
\usepackage{tikz}
\usetikzlibrary{arrows.meta,positioning,fit,backgrounds}

\newtheorem{proposition}{Proposition}
\newtheorem{lemma}{Lemma}

\title{Asymptotic-Preserving Physics-Informed Neural Networks for barotropic Euler equations in the weakly compressible regime}

\author{
Megala Anandan\footnote{Institute for Mathematics, Johannes Gutenberg University of Mainz, Germany.\newline E-mail: \href{mailto:manandan@uni-mainz.de}{manandan@uni-mainz.de}\quad ORCID: \href{https://orcid.org/0000-0003-4631-3996}{0000-0003-4631-3996}.}
}

\date{}

\begin{document}
\maketitle

\begin{abstract}
Physics-informed neural networks (PINNs) minimise the residuals of partial differential equations and are known to struggle with stiff problems, such as the weakly compressible regime of the Euler equations at small Mach number $\varepsilon$. We propose an asymptotic-preserving PINN (AP-PINN) for the barotropic Euler equations, built on the low Mach number expansion $(\rho, \mathbf{u}) = (\rho_0, \mathbf{u}_0) + \varepsilon^2(\rho_2, \mathbf{u}_2) + \mathcal{O}(\varepsilon^3)$. The leading-order velocity is a neural network followed by an exact discrete Leray projection; the pressure and density corrections and the curl-free part of $\mathbf{u}_2$ follow from spectral elliptic solves; and only the solenoidal part of $\mathbf{u}_2$ is learned, from a vorticity closure which we derive. Hence, one trained network serves every $\varepsilon$, and $\operatorname{div}_x\mathbf{u}/\varepsilon^2$ is independent of $\varepsilon$ by construction. On the Taylor--Green vortex, the AP-PINN has velocity errors below $2\%$ and reproduces the divergence of the compressible correction within about $1\%$, uniformly for $\varepsilon$ from $10^{-3}$ to $10^{-1}$, whereas vanilla PINNs of the compressible equations deteriorate as $\varepsilon$ decreases. On the Kelvin--Helmholtz instability, neither the AP-PINN nor a vanilla PINN reproduces the roll-up from the residuals alone. With four reference snapshots per Mach number as data, the AP-PINN is the most accurate method tested between the snapshots, with errors up to three times smaller than vanilla PINNs with the same data and two to six times smaller than a data-only network. No method extrapolates reliably beyond the last snapshot, although larger networks reduce the error of the AP-PINN there, unlike that of the vanilla PINNs.
\end{abstract}

\noindent\textbf{Keywords:} Physics-informed neural networks, asymptotic-preserving schemes, Euler equations, low Mach number limit, Kelvin--Helmholtz instability, hard-constrained architectures.

\noindent\textbf{MSC 2020 Classification:} 76N15, 76M45, 68T07 (Primary); 35L65, 65M99 (Secondary)

\section{Introduction}
\label{sec:intro}

We consider the barotropic Euler equations in the weakly compressible regime,
\begin{gather}
\label{eq:mass}
\partial_t \rho + \operatorname{div}_x(\rho \mathbf{u}) = 0, \\
\label{eq:mom}
\partial_t (\rho \mathbf{u}) + \operatorname{div}_x(\rho \mathbf{u} \otimes \mathbf{u}) + \frac{1}{\varepsilon^2} \nabla_x p(\rho) = \mathbf{0},
\end{gather}
on a periodic spatial domain $\Omega \subset \mathbb{R}^2$ and time domain $[0,T]$, where $\varepsilon<1$ is the Mach number and $p(\rho) = \kappa \rho^\gamma$ with $\kappa>0$ and $\gamma>1$. These equations are applicable in atmospheric, oceanographic and geophysical flows. Klainerman and Majda \cite{klainerman_majda} proved that, for well-prepared initial data, i.e.\ $\rho(\mathbf{x},0) = \rho_0 + \mathcal{O}(\varepsilon^2)$ with a constant $\rho_0>0$ and $\operatorname{div}_x \mathbf{u}(\mathbf{x},0) = \mathcal{O}(\varepsilon^2)$, smooth solutions of \eqref{eq:mass}--\eqref{eq:mom} exist on a time interval $[0,T]$ with $T>0$ independent of $\varepsilon$, and converge to the solution of the incompressible Euler system as $\varepsilon \to 0$. Let us note that this is a local-in-time result, as is typical for quasilinear hyperbolic systems. In this regime, the pressure and density deviate from constant states by $\mathcal{O}(\varepsilon^2)$ and the velocity field is divergence-free at leading order; this motivates the formal asymptotic expansion on which the present work is built. Numerical schemes for \eqref{eq:mass}--\eqref{eq:mom} at small $\varepsilon$ have to cope with the stiffness of the pressure term, which is scaled by $\varepsilon^{-2}$. This led to the development of the so-called \textit{asymptotic-preserving (AP)} numerical schemes \cite{jin_ap} that remain accurate and stable uniformly with respect to $\varepsilon$, in particular as $\varepsilon \to 0$, and a substantial body of work has developed implicit-explicit (IMEX) AP schemes for this regime.

Physics-informed neural networks (PINNs) \cite{raissi_pinn} offer an alternative, mesh-free approach to solving partial differential equations (PDEs) by minimising a residual loss over collocation points sampled in space-time, augmented by data or boundary/initial-condition terms. Despite considerable success on smooth, well-posed problems, PINNs are known to struggle in stiff, multiscale, or unstable regimes \cite{pinn_failure_1,pinn_failure_2}, where a small residual loss does not guarantee that the network has learned the physically correct solution. The weakly compressible regime is one such case, and a generic PINN has no mechanism forcing it to respect the $\varepsilon$-uniform structure in \eqref{eq:mass}--\eqref{eq:mom}. In this paper, we build this structure into the network architecture itself, following the low Mach number expansion, so that the asymptotic-preserving property holds for every trained network.

\subsection{Related work}
\label{sec:related_work}

\paragraph{Asymptotic-preserving schemes.} Numerical discretisation techniques have been popular for finding approximate solutions of PDEs. Both explicit and implicit numerical schemes for multiscale nonlinear PDEs are computationally inefficient, as the former requires an $\varepsilon$-dependent time-step restriction for stability and the latter requires iterative solvers. In order to overcome this drawback, the computationally efficient numerical approximations of multiscale PDEs that remain consistent and stable uniformly with respect to the small physical parameter (Knudsen number, Mach number, relaxation time) have been introduced by \cite{jin_ap,jin_pareschi_unified}; see \cite{hu_jin_li} for a review. Such methods are known as AP schemes, and they typically involve IMEX time discretisation with implicit and explicit treatments of stiff and non-stiff terms respectively. Following this, several finite-volume, finite-difference and discontinuous Galerkin AP schemes have been developed for a wide range of multiscale kinetic and fluid systems: for kinetic equations and hyperbolic relaxation systems in the low Knudsen number, diffusive, high-field and strongly magnetised regimes \cite{klar_ap,filbet_kin,pareschi_kin,crouseilles_ap1,crouseilles_ap2,anandan_kin1,anandan_kin2,jingmei_qiu}; for the compressible Euler equations at low Mach number \cite{noelle_lowmach,lukacova,marie_helene_vignal,thomann,tavelli_dumbser,boscheri_allmach,anandan_sema,anandan_apes,anandan_relenergy,orlando}; and for a range of multiscale kinetic and hyperbolic balance laws, including kinetic chemotaxis models \cite{chertock_ap}.

\paragraph{Physics-informed neural networks.} The use of a neural network to approximate the solution of a differential equation, trained against a residual-based loss via automatic differentiation, goes back to \cite{lagaris_pinn_precursor}; this approach was later popularised under the name physics-informed neural networks (PINNs) \cite{raissi_pinn} (see \cite{karniadakis_piml} for a review), which augments the residual loss with data or boundary/initial-condition terms. PINNs have since been extended in numerous directions, including domain-decomposition variants for improved scalability and the ability to represent discontinuous or multiscale solutions \cite{jagtap_xpinn}, hard-constraint formulations that satisfy boundary or initial conditions exactly through the trial function rather than through a loss penalty \cite{sukumar_hard_constraint}, and direct applications to high-speed, shock-containing compressible flow \cite{mao_pinn_highspeed}. Known training pathologies include causality violation \cite{wang_causality} and spectral bias, an implicit tendency to fit low-frequency components of a solution before high-frequency ones \cite{wang_spectral_bias}; more broadly, PINNs can fail to learn the physically correct solution for even moderately stiff or multiscale problems \cite{pinn_failure_1,pinn_failure_2}.

For fluid flows, PINNs have been applied extensively to the incompressible Navier--Stokes equations \cite{nsfnets}, where the divergence-free constraint is typically imposed as a residual term in the loss, relaxed through an artificial-compressibility formulation \cite{cibik_ac}, or handled by a segregated, projection-inspired training strategy \cite{zhang_simpinn}. For the compressible Euler equations, PINNs have been developed for shock-containing flows \cite{mao_pinn_highspeed}, for steady parametric sub- and supersonic flows \cite{wassing_param} and for transonic flow around an airfoil \cite{wassing_transonic}, as well as through relaxation-based formulations for hyperbolic conservation laws \cite{zhou_relaxnn}. Weakly compressible flows have also been addressed within a PINN framework, through a kinetic (Galerkin--Boltzmann) formulation of the problem \cite{aygun_gb}. To the best of our knowledge, none of the compressible and weakly compressible approaches above is designed to remain consistent as the Mach number tends to zero, and none enforces the divergence-free structure of the incompressible limit exactly.

\paragraph{Asymptotic-preserving neural networks.} A more recent line of research builds AP structure directly into neural-network solvers for multiscale kinetic and related transport models. The central idea is to reformulate the model through a micro--macro or even--odd decomposition, so that the training objective itself degenerates consistently to the limiting macroscopic equation as the small parameter vanishes; this carries the classical micro--macro AP methodology \cite{jin_pareschi_unified,crouseilles_ap1} over to the neural-network setting. Such asymptotic-preserving neural networks (APNNs) have been developed for the linear transport equation in the diffusive scaling \cite{jin_apnn_linear} and for the Boltzmann--BGK equation \cite{jin_apnn}; closely related constructions treat discrete-velocity hyperbolic models with relaxation, such as the Goldstein--Taylor system and hyperbolic compartmental models of epidemic spread \cite{bertaglia_epidemic,bertaglia_gt}. The framework has since been developed for grey nonlinear radiative transfer \cite{apnn_radiative,apnn_grte_evenodd,apnn_rt,apnn_maiapnn}, linear radiative transfer \cite{apnn_ma} and, more generally, for the radiative transfer equation \cite{apnn_bf,apnn_uniform_rt}, with uniformly stable \cite{lu_wang_xu} and random-feature \cite{aprfm} variants; for the high-field regime of the Vlasov--Poisson--Fokker--Planck system \cite{apnn_vpfp} and of the semiconductor Boltzmann equation, including inverse problems and bi-fidelity formulations \cite{apnn_sbe,apnn_sbe_bifid}; and, on the operator-learning side, through convolutional and multiple-input DeepONets \cite{apcon,apmionet}. Further contributions provide AP surrogates for uncertainty quantification in kinetic equations \cite{apnn_cdp_surrogate,apnn_cdp_plasma,aptnn}, including tensor-neural-network formulations \cite{apnn_cdp_plasma,aptnn}, and error estimates for physics-informed and asymptotic-preserving neural networks applied to Boltzmann-type equations \cite{pinn_boltz_err,apnn_boltz_err}.

To the best of our knowledge, the existing APNN constructions address kinetic and relaxation-type models, whose singular limits are diffusive, drift--diffusive or hydrodynamic, and typically encode the AP property in the loss function through a micro--macro (or even--odd) decomposition. The singular low Mach number limit of the compressible Euler equations, where the small parameter is the Mach number rather than a Knudsen number and the limit is incompressible flow subject to a divergence constraint, is not covered by this literature, nor by the PINN approaches to compressible and weakly compressible flow discussed above. This paper addresses that gap. Rather than building AP structure into the loss function via a micro--macro decomposition, as in the kinetic APNN literature, we build it into the network architecture itself, through the exact divergence-free projection and elliptic closure of \Cref{sec:architecture}, so that the asymptotic-preserving property holds for any trained network, rather than only as a consequence of the loss having reached a small value.

\subsection{Main contributions}
The main contributions of this paper are as follows.

\begin{itemize}
\item We propose an AP-PINN architecture for the barotropic Euler equations in the weakly compressible regime (\Cref{sec:architecture}). The leading-order velocity $\mathbf{u}_0$ is represented by a neural network followed by a discrete Leray projection, which is exact up to round-off; the pressure and density corrections $p_2$, $\rho_2$ and the curl-free part of $\mathbf{u}_2$ are computed from spectral elliptic solves; and the solenoidal part of $\mathbf{u}_2$ is represented by a second network, trained on a vorticity closure and an equation for its mean, which we derive from the $\mathcal{O}(\varepsilon^2)$ momentum equation (\Cref{sec:vorticity_closure}). The networks are trained along the one-way coupling of the asymptotic hierarchy.

\item We show that, for any trained parameters, $\operatorname{div}_x\mathbf{u} = \mathcal{O}(\varepsilon^2)$ 
and the reconstruction converges to the incompressible limit as $\varepsilon\to 0$ (\Cref{prop:ap}), and that the residuals of the compressible equations are controlled by the training residuals up to $\mathcal{O}(\varepsilon^4)$ (\Cref{prop:consistency}). In particular, the training loss does not depend on $\varepsilon$, so that one trained network serves all Mach numbers.

\item On the Taylor--Green vortex, we show that the AP-PINN reproduces the closed-form leading-order solution and the divergence of the compressible correction uniformly in $\varepsilon$, and we compare it with three vanilla PINN formulations, of the compressible equations, of the compressible equations in rescaled variables, and of the incompressible equations (\Cref{sec:tg}).

\item On the Kelvin--Helmholtz instability, we show that physics-informed training alone, with or without the AP structure, does not reproduce the roll-up, and we compare the AP-PINN with vanilla PINNs and with a network trained on data alone when a few reference snapshots are available. The AP-PINN gives the most accurate solution between the snapshots (\Cref{sec:kh}).

\item We confirm the asymptotic-preserving property numerically for $\varepsilon$ from $10^{-3}$ to $0.8$ on both case studies, and study the sensitivity of the AP-PINN to the number of training epochs, the network capacity and the collocation resolution. We show that larger networks reduce the error of the AP-PINN after the last snapshot, whereas they do not reduce that of the vanilla PINNs (\Cref{sec:convergence}).
\end{itemize}

\subsection{Outline}
The remainder of the paper is organised as follows. In \Cref{sec:model}, we recall the low Mach number expansion and derive the elliptic problems and the vorticity closure on which the architecture is built. In \Cref{sec:architecture}, we present the AP-PINN architecture, prove its asymptotic-preserving and consistency properties, and describe the training. In \Cref{sec:tg}, we apply the AP-PINN to the Taylor--Green vortex and compare it with vanilla PINNs. In \Cref{sec:kh}, we consider the Kelvin--Helmholtz instability, with and without reference data. In \Cref{sec:convergence}, we study the sensitivity of the results to the training parameters and compare the AP-PINN and the vanilla PINNs with larger networks, and in \Cref{sec:conclusion}, we conclude.

\section{Mathematical model}
\label{sec:model}

\subsection{Formal asymptotic expansion}
\label{sec:expansion}
In this section, we recall the formal low Mach number expansion of \eqref{eq:mass}--\eqref{eq:mom} on which the architecture of \Cref{sec:architecture} is built. Throughout, $\Omega$ is the two-dimensional periodic domain (torus), the pressure law $p(\rho)=\kappa\rho^\gamma$ is smooth for $\rho>0$, and $\langle f \rangle := |\Omega|^{-1}\int_\Omega f\,d\mathbf{x}$ denotes the spatial mean of a function $f$. We insert the ansatz
\begin{equation}
\label{eq:ap_expansion}
\rho = \rho_0 + \varepsilon^2 \rho_2 + \mathcal{O}(\varepsilon^3), \qquad
\mathbf{u} = \mathbf{u}_0 + \varepsilon^2 \mathbf{u}_2 + \mathcal{O}(\varepsilon^3), \qquad
p = p_0 + \varepsilon^2 p_2 + \mathcal{O}(\varepsilon^3),
\end{equation}
with a constant $\rho_0>0$, into \eqref{eq:mass}--\eqref{eq:mom}. Expanding the pressure law about $\rho_0$, we obtain $p(\rho) = p_0 + \varepsilon^2 c_0^2 \rho_2 + \mathcal{O}(\varepsilon^3)$, where $p_0 = p(\rho_0)$ and $c_0^2 = p'(\rho_0) = \gamma\kappa\rho_0^{\gamma-1}$, and hence
\begin{equation}
\label{eq:eos2}
p_2 = c_0^2\, \rho_2 .
\end{equation}
Collecting equal powers of $\varepsilon$, the $\mathcal{O}(\varepsilon^{-2})$ terms of \eqref{eq:mom} give $\nabla_x p_0 = \mathbf{0}$, which is consistent with $\rho_0$ being constant, and the $\mathcal{O}(1)$ terms of \eqref{eq:mass}--\eqref{eq:mom} yield
\begin{gather}
\label{eq:u0_div}
\operatorname{div}_x \mathbf{u}_0 = 0, \\
\label{eq:u0_mom}
\partial_t \mathbf{u}_0 + \operatorname{div}_x(\mathbf{u}_0 \otimes \mathbf{u}_0) + \frac{\nabla_x p_2}{\rho_0} = \mathbf{0},
\end{gather}
which is the incompressible Euler system, with $p_2$ in the role of the incompressible pressure. 

The ansatz \eqref{eq:ap_expansion} contains no $\mathcal{O}(\varepsilon)$ terms, which is consistent for the well-prepared initial data of \cite{klainerman_majda}. Indeed, if terms $\varepsilon\rho_1$, $\varepsilon\mathbf{u}_1$ and $\varepsilon p_1$ with $p_1 = c_0^2\rho_1$ are included, the $\mathcal{O}(\varepsilon^{-1})$ terms of \eqref{eq:mom} give $\nabla_x p_1 = \mathbf{0}$, so that $\rho_1$ depends on $t$ only. The spatial means of the $\mathcal{O}(1)$ and $\mathcal{O}(\varepsilon)$ terms of \eqref{eq:mass} show that $\rho_0$ and $\rho_1$ are constant in time; since the total mass is conserved, we may take $\rho_0$ as the mean density, so that $\rho_1 = 0$. The same terms of \eqref{eq:mass} then give $\operatorname{div}_x\mathbf{u}_0 = \operatorname{div}_x\mathbf{u}_1 = 0$, and the $\mathcal{O}(\varepsilon)$ terms of \eqref{eq:mom} are the incompressible Euler equations linearised about $\mathbf{u}_0$, for $\mathbf{u}_1$ with the pressure $p_3$. Hence, $\mathbf{u}_1$ vanishes for all times if it vanishes initially, and $\nabla_x p_3 = \mathbf{0}$; otherwise, $\varepsilon\mathbf{u}_1$ is a divergence-free perturbation of $\mathbf{u}_0$, which can be absorbed into $\mathbf{u}_0$, since $\mathbf{u}_0 + \varepsilon\mathbf{u}_1$ satisfies \eqref{eq:u0_div}--\eqref{eq:u0_mom} up to $\mathcal{O}(\varepsilon^2)$.

Taking the divergence of \eqref{eq:u0_mom} and using \eqref{eq:u0_div}, we obtain the elliptic problem
\begin{equation}
\label{eq:poisson}
-\Delta_x p_2 = \rho_0\, \operatorname{div}_x\!\big(\operatorname{div}_x(\mathbf{u}_0 \otimes \mathbf{u}_0)\big).
\end{equation}
Since $-\Delta_x$ annihilates constants, \eqref{eq:poisson} determines $p_2$ only up to a function of time. We fix it by
\begin{equation}
\label{eq:mean_p2}
\langle p_2 \rangle = 0 \qquad \text{for all } t\in[0,T].
\end{equation}
This choice has no influence on $\mathbf{u}_0$, since only $\nabla_x p_2$ enters \eqref{eq:u0_mom}. Let us note, however, that it is not merely a convention for the density: by \eqref{eq:eos2}, it is equivalent to $\langle \rho_2\rangle = 0$, i.e.\ $\rho_0$ is the mean density and the total mass $\rho_0|\Omega|$ is conserved exactly; moreover, it guarantees the solvability of \eqref{eq:poisson_u2cf} below.

The $\mathcal{O}(\varepsilon^2)$ terms of the mass equation \eqref{eq:mass} give
\begin{equation}
\label{eq:rho2_evolution}
\partial_t \rho_2 + \rho_0 \operatorname{div}_x \mathbf{u}_2 + \operatorname{div}_x(\rho_2 \mathbf{u}_0) = 0,
\end{equation}
which determines $\operatorname{div}_x \mathbf{u}_2$ once $\rho_2$ and $\mathbf{u}_0$ are known. On the periodic domain, every smooth vector field admits the Helmholtz--Hodge decomposition \cite{Helmholtz1858,majda_bertozzi}
\begin{equation}
\label{eq:hodge}
\mathbf{u}_2 = \nabla_x \chi + \nabla_x^{\perp}\psi + \bar{\mathbf{u}}_2(t), \qquad \nabla_x^{\perp} := (\partial_{x_2}, -\partial_{x_1}), \qquad \bar{\mathbf{u}}_2 := \langle \mathbf{u}_2 \rangle,
\end{equation}
with scalar potentials $\chi$, $\psi$. We call $\mathbf{u}_2^{\mathrm{cf}} := \nabla_x\chi$ the curl-free part and $\mathbf{u}_2^{\mathrm{sol}} := \nabla_x^{\perp}\psi + \bar{\mathbf{u}}_2$ the solenoidal part of $\mathbf{u}_2$; in particular, $\operatorname{div}_x \mathbf{u}_2 = \Delta_x \chi$ and $\operatorname{curl}\mathbf{u}_2 = \operatorname{curl}\mathbf{u}_2^{\mathrm{sol}} = -\Delta_x\psi$, where $\operatorname{curl}\mathbf{v} := \partial_{x_1}v_2 - \partial_{x_2}v_1$. Inserting \eqref{eq:hodge} into \eqref{eq:rho2_evolution}, we obtain the Poisson equation
\begin{equation}
\label{eq:poisson_u2cf}
\Delta_x \chi = -\frac{1}{\rho_0}\Big(\partial_t \rho_2 + \operatorname{div}_x(\rho_2 \mathbf{u}_0)\Big).
\end{equation}
Its right-hand side has zero mean, since $\langle \partial_t\rho_2\rangle = 0$ by \eqref{eq:eos2}--\eqref{eq:mean_p2}; hence $\chi$ is well defined up to an additive constant, which does not affect $\mathbf{u}_2^{\mathrm{cf}} = \nabla_x\chi$. The solenoidal part $\mathbf{u}_2^{\mathrm{sol}}$ is determined by the vorticity closure of \Cref{sec:vorticity_closure}, with the exception of its mean $\bar{\mathbf{u}}_2$, which is invisible to the curl and is fixed by \eqref{eq:mean_u2} below.

\paragraph{Prepared initial data.} Besides containing no $\mathcal{O}(\varepsilon)$ terms, the ansatz \eqref{eq:ap_expansion} contains no fast time scale $t/\varepsilon$. For it to be consistent at $t=0$, the initial data
\begin{equation}
\label{eq:initial_data}
\rho(\mathbf{x},0) = \rho_0 + \varepsilon^2 \rho_2^0(\mathbf{x}), \qquad
\mathbf{u}(\mathbf{x},0) = \mathbf{u}_0^0(\mathbf{x}) + \varepsilon^2 \mathbf{u}_2^0(\mathbf{x}),
\end{equation}
must therefore be compatible with the hierarchy \eqref{eq:u0_div}--\eqref{eq:poisson_u2cf}, that is,
\begin{equation}
\label{eq:compatibility}
\text{(C1)}\ \ \operatorname{div}_x \mathbf{u}_0^0 = 0, \qquad
\text{(C2)}\ \ \rho_2^0 = \frac{p_2^0}{c_0^2}, \qquad
\text{(C3)}\ \ \operatorname{div}_x \mathbf{u}_2^0 = -\frac{1}{\rho_0}\Big(\partial_t\rho_2\big|_{t=0} + \operatorname{div}_x\big(\rho_2^0\mathbf{u}_0^0\big)\Big),
\end{equation}
where $p_2^0$ is the solution of \eqref{eq:poisson}--\eqref{eq:mean_p2} with $\mathbf{u}_0 = \mathbf{u}_0^0$, and $\partial_t\rho_2|_{t=0} = c_0^{-2}\,\partial_t p_2|_{t=0}$ is determined by $\mathbf{u}_0^0$ through \eqref{eq:u0_div}--\eqref{eq:u0_mom}. Condition (C1) is the classical well-preparedness of \cite{klainerman_majda}; conditions (C2)--(C3) exclude acoustic waves at $\mathcal{O}(\varepsilon^2)$. Indeed, the linearised acoustic system $\partial_t\rho' + \rho_0\operatorname{div}_x\mathbf{u}' = 0$, $\partial_t\mathbf{u}' + c_0^2\nabla_x\rho'/(\rho_0\varepsilon^2) = \mathbf{0}$ conserves the energy $\frac{c_0^2}{2\rho_0\varepsilon^2}\|\rho'\|_{L^2}^2 + \frac{\rho_0}{2}\|\mathbf{u}'\|_{L^2}^2$; an initial density imbalance $\rho' = \varepsilon^2\big(\rho_2^0 - p_2^0/c_0^2\big)$ thus carries an acoustic energy of order $\varepsilon^2$, which is exchanged with an acoustic velocity of order $\varepsilon$, and \eqref{eq:ap_expansion} fails. We will see in \Cref{sec:architecture} that the architecture enforces (C1), (C2) and the curl-free part of (C3) by construction, at every time; it therefore approximates the slow, acoustic-free solution described by \eqref{eq:ap_expansion}.

\subsection{Vorticity closure}
\label{sec:vorticity_closure}

In this section, we derive the equation that determines the solenoidal part $\mathbf{u}_2^{\mathrm{sol}}$. The $\mathcal{O}(\varepsilon^2)$ vorticity $\omega_2 := \operatorname{curl}\mathbf{u}_2$ satisfies a transport equation obtained from the next order of the expansion. For a barotropic pressure law, the baroclinic production term vanishes identically, and the equation closes as
\begin{equation}
\label{eq:vorticity_closure}
\partial_t \omega_2 + \mathbf{u}_0 \cdot \nabla_x \omega_2 + \left(\mathbf{u}_2^{\mathrm{cf}}+\mathbf{u}_2^{\mathrm{sol}}\right) \cdot \nabla_x \omega_0 + \omega_0 \operatorname{div}_x\mathbf{u}_2^{\mathrm{cf}} = 0,
\end{equation}
where $\omega_0 := \operatorname{curl}\mathbf{u}_0$. Given $\mathbf{u}_0$ and $\mathbf{u}_2^{\mathrm{cf}}$, \eqref{eq:vorticity_closure} is a \emph{linear} equation for $\mathbf{u}_2^{\mathrm{sol}}$, which enters both through $\omega_2 = \operatorname{curl}\mathbf{u}_2^{\mathrm{sol}}$ and through the term $\mathbf{u}_2^{\mathrm{sol}}\cdot\nabla_x\omega_0$. It is used as a residual term for the solenoidal correction network in \Cref{sec:architecture}.

We derive \eqref{eq:vorticity_closure} from the next order of the formal expansion, working with the momentum equation in primitive variables, obtained by dividing \eqref{eq:mom} by $\rho>0$ and using \eqref{eq:mass}:
\begin{equation}
\label{eq:mom_primitive}
\partial_t \mathbf{u} + (\mathbf{u}\cdot\nabla_x)\mathbf{u} + \frac{1}{\rho\varepsilon^2}\nabla_x p(\rho) = \mathbf{0}.
\end{equation}

\begin{lemma}[Two-dimensional vorticity identity]
\label{lem:vort_advection}
Let $\mathbf{a}, \mathbf{b}: \Omega \to \mathbb{R}^2$ be smooth vector fields. Then
\begin{equation}
\label{eq:vort_identity_general}
\operatorname{curl}\big[(\mathbf{a}\cdot\nabla_x)\mathbf{b} + (\mathbf{b}\cdot\nabla_x)\mathbf{a}\big] = \mathbf{a}\cdot\nabla_x(\operatorname{curl}\mathbf{b}) + \mathbf{b}\cdot\nabla_x(\operatorname{curl}\mathbf{a}) + (\operatorname{curl}\mathbf{a})(\operatorname{div}_x\mathbf{b}) + (\operatorname{div}_x\mathbf{a})(\operatorname{curl}\mathbf{b}).
\end{equation}
In particular, if $\operatorname{div}_x \mathbf{a} = 0$, then
\begin{equation}
\label{eq:vort_advection_identity}
\operatorname{curl}\big[(\mathbf{a}\cdot\nabla_x)\mathbf{b} + (\mathbf{b}\cdot\nabla_x)\mathbf{a}\big] = \mathbf{a}\cdot\nabla_x(\operatorname{curl}\mathbf{b}) + \mathbf{b}\cdot\nabla_x(\operatorname{curl}\mathbf{a}) + (\operatorname{curl}\mathbf{a})(\operatorname{div}_x\mathbf{b}).
\end{equation}
\end{lemma}
\begin{proof}
We write $\partial_i := \partial_{x_i}$ and sum over the repeated index $j\in\{1,2\}$. By the product rule,
\begin{equation*}
\operatorname{curl}\big[(\mathbf{a}\cdot\nabla_x)\mathbf{b}\big] = \partial_1(a_j\partial_j b_2) - \partial_2(a_j\partial_j b_1) = \mathbf{a}\cdot\nabla_x(\operatorname{curl}\mathbf{b}) + \partial_1 a_j\,\partial_j b_2 - \partial_2 a_j\,\partial_j b_1,
\end{equation*}
and, interchanging the roles of $\mathbf{a}$ and $\mathbf{b}$, the analogous identity holds for $\operatorname{curl}[(\mathbf{b}\cdot\nabla_x)\mathbf{a}]$. It remains to show that the sum of the remaining first-order products,
\begin{equation*}
S := \partial_1 a_j\,\partial_j b_2 - \partial_2 a_j\,\partial_j b_1 + \partial_1 b_j\,\partial_j a_2 - \partial_2 b_j\,\partial_j a_1,
\end{equation*}
equals the last two terms of \eqref{eq:vort_identity_general}. Writing out the eight terms of $S$ and grouping them pairwise, we obtain
\begin{equation*}
S = \partial_1 b_2(\partial_1 a_1 + \partial_2 a_2) - \partial_2 b_1(\partial_1 a_1 + \partial_2 a_2) + \partial_1 a_2(\partial_1 b_1 + \partial_2 b_2) - \partial_2 a_1(\partial_1 b_1 + \partial_2 b_2),
\end{equation*}
that is, $S = (\operatorname{div}_x\mathbf{a})(\operatorname{curl}\mathbf{b}) + (\operatorname{curl}\mathbf{a})(\operatorname{div}_x\mathbf{b})$, which proves \eqref{eq:vort_identity_general}. Setting $\operatorname{div}_x\mathbf{a}=0$ gives \eqref{eq:vort_advection_identity}.
\end{proof}

\begin{lemma}[Derivation of the vorticity closure]
\label{lem:vort_closure}
Let the formal expansion \eqref{eq:ap_expansion} hold up to $\mathcal{O}(\varepsilon^4)$, with no $\mathcal{O}(\varepsilon)$ terms, and let $p=p(\rho)$ be barotropic. Then $\omega_2 = \operatorname{curl}\mathbf{u}_2$ satisfies \eqref{eq:vorticity_closure}, and the mean $\bar{\mathbf{u}}_2 = \langle\mathbf{u}_2\rangle$ satisfies
\begin{equation}
\label{eq:mean_u2}
\frac{d\bar{\mathbf{u}}_2}{dt} = \big\langle \mathbf{u}_0 \operatorname{div}_x \mathbf{u}_2 \big\rangle .
\end{equation}
\end{lemma}
\begin{proof}
We write $\rho=\rho_0+\varepsilon^2\rho_2+\varepsilon^3\rho_3+\mathcal{O}(\varepsilon^4)$, $\mathbf{u}=\mathbf{u}_0+\varepsilon^2\mathbf{u}_2+\varepsilon^3\mathbf{u}_3+\mathcal{O}(\varepsilon^4)$, and $p=p_0+\varepsilon^2p_2+\varepsilon^3p_3+\varepsilon^4p_4+\mathcal{O}(\varepsilon^5)$, with $p_0$ constant so $\nabla_x p_0=0$. Expanding $1/\rho=1/\rho_0-\varepsilon^2\rho_2/\rho_0^2+\mathcal{O}(\varepsilon^3)$, the pressure term in \eqref{eq:mom_primitive} is
\begin{equation}
\frac{1}{\rho\varepsilon^2}\nabla_x p(\rho) = \frac{\nabla_x p_2}{\rho_0} + \varepsilon\,\frac{\nabla_x p_3}{\rho_0} + \varepsilon^2\left(\frac{\nabla_x p_4}{\rho_0} - \frac{\rho_2\nabla_x p_2}{\rho_0^2}\right) + \mathcal{O}(\varepsilon^3),
\end{equation}
where $p_4$ denotes the $\mathcal{O}(\varepsilon^4)$ pressure coefficient. The $\mathcal{O}(\varepsilon^0)$ terms of \eqref{eq:mom_primitive} recover \eqref{eq:u0_mom}, as before. Since $\mathbf{u}$ has no $\mathcal{O}(\varepsilon^1)$ term by hypothesis, $\partial_t\mathbf{u}+(\mathbf{u}\cdot\nabla_x)\mathbf{u}$ does not contribute at $\mathcal{O}(\varepsilon^1)$ and consistency of \eqref{eq:mom_primitive} at this order yields $\nabla_x p_3 = 0$. Thus the $\mathcal{O}(\varepsilon^2)$ terms of \eqref{eq:mom_primitive} are:
\begin{equation}
\label{eq:mom_eps2}
\partial_t \mathbf{u}_2 + (\mathbf{u}_0\cdot\nabla_x)\mathbf{u}_2 + (\mathbf{u}_2\cdot\nabla_x)\mathbf{u}_0 + \frac{\nabla_x p_4}{\rho_0} - \frac{\rho_2\nabla_x p_2}{\rho_0^2} = \mathbf{0}.
\end{equation}
Before taking the curl of \eqref{eq:mom_eps2}, let us observe that
\begin{equation}
\operatorname{curl}\!\left(\frac{\rho_2\nabla_x p_2}{\rho_0^2}\right) = \frac{1}{\rho_0^2}\Big[\rho_2\operatorname{curl}(\nabla_x p_2) + \nabla_x\rho_2 \times \nabla_x p_2\Big] = \frac{1}{\rho_0^2}\,\nabla_x\rho_2 \times \nabla_x p_2
\end{equation}
which is the baroclinic vorticity-production term. Since $p_2 = c_0^2\rho_2$ with $c_0^2$ constant, we have $\nabla_x p_2 = c_0^2\nabla_x\rho_2$ and hence $\nabla_x\rho_2\times\nabla_x p_2 = 0$.

Taking the curl of \eqref{eq:mom_eps2}, the term $\operatorname{curl}(\nabla_x p_4/\rho_0)$ vanishes identically, since the curl of any gradient is zero, for any scalar $p_4$; together with the baroclinic term just shown to vanish, this eliminates both pressure-related terms of \eqref{eq:mom_eps2} from the curl entirely. Thus, we have $\operatorname{curl}\big[\partial_t\mathbf{u}_2 + (\mathbf{u}_0\cdot\nabla_x)\mathbf{u}_2 + (\mathbf{u}_2\cdot\nabla_x)\mathbf{u}_0\big] = 0$. Since $\operatorname{curl}(\partial_t\mathbf{u}_2) = \partial_t\operatorname{curl}(\mathbf{u}_2) = \partial_t\omega_2$, and $\operatorname{div}_x\mathbf{u}_0=0$ by \eqref{eq:u0_div}, \Cref{lem:vort_advection} applies with $\mathbf{a}=\mathbf{u}_0$, $\mathbf{b}=\mathbf{u}_2$, giving
\begin{equation}
\partial_t\omega_2 + \mathbf{u}_0\cdot\nabla_x\omega_2 + \mathbf{u}_2\cdot\nabla_x\omega_0 + \omega_0\operatorname{div}_x\mathbf{u}_2 = 0,
\end{equation}
which is \eqref{eq:vorticity_closure}, since $\mathbf{u}_2 = \mathbf{u}_2^{\mathrm{cf}}+\mathbf{u}_2^{\mathrm{sol}}$ and $\operatorname{div}_x\mathbf{u}_2 = \operatorname{div}_x\mathbf{u}_2^{\mathrm{cf}}$.

It remains to show \eqref{eq:mean_u2}. Taking the spatial mean of \eqref{eq:mom_eps2}, the means of $\nabla_x p_4$ and of $\rho_2\nabla_x p_2 = \nabla_x(p_2^2)/(2c_0^2)$ vanish on the periodic domain. Further, $(\mathbf{u}_0\cdot\nabla_x)\mathbf{u}_2 = \operatorname{div}_x(\mathbf{u}_2\otimes\mathbf{u}_0)$ by \eqref{eq:u0_div}, and $(\mathbf{u}_2\cdot\nabla_x)\mathbf{u}_0 = \operatorname{div}_x(\mathbf{u}_0\otimes\mathbf{u}_2) - \mathbf{u}_0\operatorname{div}_x\mathbf{u}_2$, so that only the last term has a nonzero mean. Hence, we obtain \eqref{eq:mean_u2}.
\end{proof}

Let us note that \eqref{eq:mean_u2} expresses the conservation of total momentum at $\mathcal{O}(\varepsilon^2)$: using \eqref{eq:rho2_evolution} and \eqref{eq:u0_mom}, it is equivalent to $\frac{d}{dt}\big(\rho_0\bar{\mathbf{u}}_2 + \langle\rho_2\mathbf{u}_0\rangle\big) = \mathbf{0}$. Together, \eqref{eq:poisson_u2cf}, \eqref{eq:vorticity_closure} and \eqref{eq:mean_u2} determine $\mathbf{u}_2$ from $\mathbf{u}_0$ and the initial datum $\mathbf{u}_2^0$: \eqref{eq:poisson_u2cf} gives $\nabla_x\chi$, \eqref{eq:vorticity_closure} gives $\omega_2 = -\Delta_x\psi$ and hence $\nabla_x^{\perp}\psi$, and \eqref{eq:mean_u2} gives $\bar{\mathbf{u}}_2$.

\section{AP-PINN architecture}
\label{sec:architecture}

The central design principle of this work is to hard-constrain every part of the asymptotic structure in \Cref{sec:model} that is known analytically, and to use neural networks only for the parts that are not: the leading-order velocity field's spatio-temporal dynamics ($\mathbf{u}_0$), and the $\mathcal{O}(\varepsilon^2)$ solenoidal velocity correction ($\mathbf{u}_2^{\mathrm{sol}}$). All spatial fields are discretised on a uniform $N\times N$ grid on $\Omega$, on which every spectral operation described below (differentiation, projection, and elliptic solves) is performed. Let us note that, in contrast to standard PINNs, the method is therefore not mesh-free in space: spatial operators are evaluated by Fourier collocation on this grid, while the dependence on $t$ is represented continuously by the networks and differentiated by automatic differentiation. \Cref{tab:hierarchy} summarises which fields of the expansion of \Cref{sec:model} are learned and which are computed exactly.

\begin{table}[h!]
\centering
\begin{tabular}{@{}llll@{}}
\toprule
Field & Governing relation & Treatment & Constraint satisfied \\
\midrule
$\mathbf{u}_0$ & \eqref{eq:u0_div}--\eqref{eq:u0_mom} & learned, $\Pi[\mathcal{N}_\theta]$ & $\operatorname{div}_x\mathbf{u}_0 = 0$ \\
$p_2$ & \eqref{eq:poisson}, \eqref{eq:mean_p2} & spectral Poisson solve & \eqref{eq:poisson}, $\langle p_2\rangle = 0$ \\
$\rho_2$ & \eqref{eq:eos2} & algebraic & $\rho_2 = p_2/c_0^2$ \\
$\mathbf{u}_2^{\mathrm{cf}} = \nabla_x\chi$ & \eqref{eq:poisson_u2cf} & spectral Poisson solve & \eqref{eq:rho2_evolution} \\
$\mathbf{u}_2^{\mathrm{sol}}$ & \eqref{eq:vorticity_closure}, \eqref{eq:mean_u2} & learned, $\Pi[\mathcal{N}_\phi]$ & $\operatorname{div}_x\mathbf{u}_2^{\mathrm{sol}} = 0$ \\
\bottomrule
\end{tabular}
\caption{Fields of the asymptotic expansion and their treatment in the AP-PINN architecture. Only $\mathbf{u}_0$ and $\mathbf{u}_2^{\mathrm{sol}}$ are learned; their governing relations enter the loss as residuals, whereas all other relations hold by construction.}
\label{tab:hierarchy}
\end{table}

\subsection{Leading-order velocity network and divergence-free projection}
The leading-order velocity is represented as
\begin{equation}
\label{eq:u0_arch}
\mathbf{u}_0(\mathbf{x},t) = \Pi\big[\mathcal{N}_\theta(\mathbf{x},t)\big],
\end{equation}
where $\mathcal{N}_\theta$ is a multilayer perceptron with periodic Fourier input features (matching the periodicity of $\Omega$), and $\Pi$ is the discrete Leray projection onto divergence-free fields, defined so that its Fourier transform satisfies
\begin{equation}
\label{eq:leray_projection}
\widehat{\Pi \mathbf{v}}(\mathbf{k}) = \hat{\mathbf{v}}(\mathbf{k}) - \frac{\big(\mathbf{k}\cdot\hat{\mathbf{v}}(\mathbf{k})\big)\,\mathbf{k}}{|\mathbf{k}|^2}, \qquad \mathbf{k} \neq 0,
\end{equation}
with the mean ($\mathbf{k}=0$) mode left unaffected. Here, $\mathbf{k}$ denotes the wavenumber vector of the spectral derivative, in which, as is standard for odd derivatives on a grid with an even number of points, the Nyquist wavenumber $N/2$ is set to zero; the modes for which both components of $\mathbf{k}$ then vanish are left unaffected as well, and they have zero discrete divergence. A direct computation confirms that \eqref{eq:leray_projection} removes divergence exactly, mode by mode:
\begin{equation}
i\mathbf{k}\cdot\widehat{\Pi \mathbf{v}}(\mathbf{k}) = i\mathbf{k}\cdot\hat{\mathbf{v}}(\mathbf{k}) - \frac{i\big(\mathbf{k}\cdot\hat{\mathbf{v}}(\mathbf{k})\big)|\mathbf{k}|^2}{|\mathbf{k}|^2} = 0, \qquad \mathbf{k} \neq 0.
\end{equation}
Since this is a linear operation on a finite set of Fourier coefficients, it is an exact algebraic identity for the field as represented on the grid, up to floating-point round-off; it makes no claim about content the $N\times N$ grid cannot resolve in the first place. Unlike the nonlinear terms in \Cref{sec:elliptic_closure} and \Cref{sec:vorticity_closure}, $\Pi$ never forms a product of two fields, so no dealiasing is needed here. Since $\Pi$ is applied \emph{after} the network, not as a soft penalty, $\operatorname{div}_x \mathbf{u}_0 = 0$ holds in this exact sense for every set of network parameters $\theta$, not only at convergence.

\subsection{Elliptic solves and equation-of-state closure}
\label{sec:elliptic_closure}
Given $\mathbf{u}_0$ from \eqref{eq:u0_arch}, the correction fields $p_2$, $\rho_2$, and $\mathbf{u}_2^{\mathrm{cf}}$ are \emph{not} learned, but evaluated directly. Since $\operatorname{div}_x\mathbf{u}_0 = 0$, the right-hand side of \eqref{eq:poisson} can be written as $f := \rho_0\operatorname{div}_x\big((\mathbf{u}_0\cdot\nabla_x)\mathbf{u}_0\big)$, which is the form we use. The products $u_{0,j}\,\partial_j u_{0,i}$ are computed pointwise on the grid and dealiased by the standard two-thirds rule \cite{Dealiasing}: both factors are truncated to the wavenumbers $|k_x|,|k_y|\leq N/3$ before they are multiplied, and the product is truncated again. Without this step, the product of two band-limited fields generates wavenumbers beyond the Nyquist limit of the grid, which alias onto the resolved modes. 
With $\hat f(\mathbf{k})$, the Fourier transform of $f$, assembled this way, $p_2$ is recovered mode-by-mode, as
\begin{equation}
\hat{p}_2(\mathbf{k}) = \frac{\hat{f}(\mathbf{k})}{|\mathbf{k}|^2}, \qquad \mathbf{k} \neq 0.
\end{equation}
The $\mathbf{k}=0$ mode is not determined by \eqref{eq:poisson}, since $-\Delta_x$ annihilates constants; we set $\hat p_2(0) = 0$, which is the normalisation \eqref{eq:mean_p2}. The density correction $\rho_2 = p_2/c_0^2$ then follows from \eqref{eq:eos2}. 
\par The potential $\chi$ in \eqref{eq:poisson_u2cf} is obtained by the same spectral procedure, with the product $\rho_2\mathbf{u}_0$ in its right-hand side dealiased in the same way, giving $\mathbf{u}_2^{\mathrm{cf}} = \nabla_x \chi$. The solenoidal correction is represented analogously to \eqref{eq:u0_arch}, by a second network composed with the same projection,
\begin{equation}
\label{eq:u2sol_arch}
\mathbf{u}_2^{\mathrm{sol}}(\mathbf{x},t) = \Pi\big[\mathcal{N}_\phi(\mathbf{x},t)\big],
\end{equation}
so that $\operatorname{div}_x\mathbf{u}_2^{\mathrm{sol}} = 0$ holds in the same exact, algebraic sense as for $\mathbf{u}_0$. The network $\mathcal{N}_\phi$ is trained against the residual of \eqref{eq:vorticity_closure}, in which $\mathbf{u}_2^{\mathrm{sol}}$ enters both through $\omega_2 = \operatorname{curl}\mathbf{u}_2^{\mathrm{sol}}$ and through $\mathbf{u}_2^{\mathrm{sol}}\cdot\nabla_x\omega_0$. Since $\Pi$ leaves the mean mode unchanged, the mean $\bar{\mathbf{u}}_2 = \langle\mathbf{u}_2^{\mathrm{sol}}\rangle$ is that of $\mathcal{N}_\phi$; it is not seen by the curl and is governed by \eqref{eq:mean_u2}. We therefore add the squared residual of \eqref{eq:mean_u2} to the training loss of $\mathcal{N}_\phi$ (\Cref{sec:loss_training}).
By construction, the reconstructed fields satisfy (C1), (C2) and the curl-free part of (C3) of \eqref{eq:compatibility} at every time, so that only $\mathbf{u}_0^0$ and the solenoidal part of $\mathbf{u}_2^0$ have to be prescribed through the initial-condition loss.

For given parameters $(\theta,\phi)$ and $\varepsilon>0$, we define the reconstructed fields
\begin{equation}
\label{eq:reconstruction}
\rho_\varepsilon := \rho_0 + \varepsilon^2\rho_2, \qquad \mathbf{u}_\varepsilon := \mathbf{u}_0 + \varepsilon^2\mathbf{u}_2, \qquad p_\varepsilon := p_0 + \varepsilon^2 p_2,
\end{equation}
where $\mathbf{u}_0$, $\mathbf{u}_2 = \mathbf{u}_2^{\mathrm{cf}}+\mathbf{u}_2^{\mathrm{sol}}$, $p_2$ and $\rho_2$ are computed by the architecture described above. Let us note that $p_\varepsilon$ is the linearisation of the pressure law, $p(\rho_\varepsilon) = p_\varepsilon + \mathcal{O}(\varepsilon^4)$. 

The following two propositions make precise in which sense the architecture is asymptotic-preserving. Both refer to the fields as computed by the architecture: grid functions on the $N\times N$ grid, whose spatial derivatives are evaluated spectrally, i.e.\ as the derivatives of their trigonometric interpolants, and whose products are dealiased as described above. They make no statement about scales that the grid does not resolve.

\begin{proposition}[Asymptotic-preserving structure]
\label{prop:ap}
Let $\mathcal{N}_\theta$, $\mathcal{N}_\phi$ be continuously differentiable functions of $(\mathbf{x},t)$ on $\Omega\times[0,T]$, as is the case for the multilayer perceptrons with smooth activation functions used here.
Then, for any fixed parameters $(\theta,\phi)$, there exists a constant $C = C(\theta,\phi)$, independent of $\varepsilon$, such that for all $\varepsilon>0$:
\begin{itemize}
\item[(i)] $\operatorname{div}_x\mathbf{u}_0 = 0$ and $\operatorname{div}_x\mathbf{u}_\varepsilon = \varepsilon^2\operatorname{div}_x\mathbf{u}_2^{\mathrm{cf}}$, with $|\operatorname{div}_x\mathbf{u}_\varepsilon| \le C\varepsilon^2$ on $\Omega\times[0,T]$;
\item[(ii)] $\rho_\varepsilon - \rho_0 = \varepsilon^2 p_2/c_0^2$ and $\langle\rho_\varepsilon\rangle = \rho_0$;
\item[(iii)] $\|(\rho_\varepsilon - \rho_0,\, \mathbf{u}_\varepsilon - \mathbf{u}_0,\, p_\varepsilon - p_0)\|_{L^\infty(\Omega\times[0,T])} \le C\varepsilon^2$, so that, as $\varepsilon\to0$, the reconstruction converges to a constant density and pressure and to the exactly divergence-free velocity $\mathbf{u}_0$. 

\end{itemize}
Moreover, the residual and initial-condition terms of the training loss do not depend on $\varepsilon$.
\end{proposition}
\begin{proof}
By construction of $\Pi$, $\operatorname{div}_x\mathbf{u}_0 = \operatorname{div}_x\mathbf{u}_2^{\mathrm{sol}} = 0$, which gives the identity in (i); (ii) follows from \eqref{eq:eos2} and \eqref{eq:mean_p2}. For the bounds, it suffices to show that $p_2$, $\mathbf{u}_2$ and $\operatorname{div}_x\mathbf{u}_2^{\mathrm{cf}}$ are bounded on $\Omega\times[0,T]$ for fixed $(\theta,\phi)$. The field $\mathbf{u}_0 = \Pi[\mathcal{N}_\theta]$ is obtained from $\mathcal{N}_\theta$ by a linear map acting on a fixed, finite set of Fourier modes; hence $\mathbf{u}_0$, $\partial_t\mathbf{u}_0$, their spatial derivatives and, likewise, $\mathbf{u}_2^{\mathrm{sol}} = \Pi[\mathcal{N}_\phi]$ and $\partial_t\mathbf{u}_2^{\mathrm{sol}}$ are continuous on $\Omega\times[0,T]$. The fields $p_2$, $\rho_2$ and $\chi$ are obtained from $\mathbf{u}_0$, $\partial_t\mathbf{u}_0$ and $\rho_2$ by products, finite Fourier multipliers and spectral Poisson solves, which are continuous operations on this finite-dimensional space; hence they are continuous as well. Since $\Omega\times[0,T]$ is compact, all these fields are bounded, with bounds depending on $(\theta,\phi)$ but not on $\varepsilon$. Finally, every residual and initial-condition term of the loss (\Cref{sec:loss_training}) involves only the fields of the hierarchy, in which $\varepsilon$ does not appear.
\end{proof}

\Cref{prop:ap} is the architectural analogue of the classical AP property of finite-volume, finite-difference or discontinuous Galerkin schemes \cite{jin_ap}: the limit $\varepsilon\to0$ of the method is a method for the limit problem, without any $\varepsilon$-dependent restriction. Here, this holds as an algebraic identity for \emph{every} choice of the trainable parameters, rather than as a consequence of the loss having reached a small value. Let us note that the constant $C(\theta,\phi)$ is not uniform in the parameters; the accuracy of the reconstruction is controlled by the training residuals, as the next result shows.

\begin{proposition}[Consistency with the compressible Euler system]
\label{prop:consistency}
For fixed parameters $(\theta,\phi)$, let
\begin{equation*}
\mathbf{r}_0 := \partial_t\mathbf{u}_0 + (\mathbf{u}_0\cdot\nabla_x)\mathbf{u}_0 + \frac{\nabla_x p_2}{\rho_0}, \qquad
\mathbf{M} := \partial_t\mathbf{u}_2 + (\mathbf{u}_0\cdot\nabla_x)\mathbf{u}_2 + (\mathbf{u}_2\cdot\nabla_x)\mathbf{u}_0 - \frac{\rho_2\nabla_x p_2}{\rho_0^2},
\end{equation*}
and let $r_\omega$ denote the residual of \eqref{eq:vorticity_closure}, i.e.\ $\mathbf{r}_0$ and $r_\omega$ are the residuals minimised in training. Let $R_m^\varepsilon$ and $\mathbf{R}_q^\varepsilon$ denote the residuals of \eqref{eq:mass} and \eqref{eq:mom}, evaluated at $(\rho_\varepsilon,\mathbf{u}_\varepsilon)$ with the exact pressure law $p(\rho_\varepsilon)$. Then $\operatorname{curl}\mathbf{M} = r_\omega$, and, for all $\varepsilon\in(0,1]$ such that $\rho_\varepsilon>0$ on $\Omega\times[0,T]$,
\begin{align}
\label{eq:consistency_mass}
R_m^\varepsilon &= \varepsilon^4 \operatorname{div}_x(\rho_2\mathbf{u}_2), \\
\label{eq:consistency_mom}
\mathbf{R}_q^\varepsilon &= \rho_0\,\mathbf{r}_0 + \varepsilon^2\Big(\rho_2\,\mathbf{r}_0 + \rho_0\,\mathbf{M} + \tfrac{1}{2}p''(\rho_0)\nabla_x\big(\rho_2^2\big)\Big) + \mathcal{O}(\varepsilon^4),
\end{align}
where the $\mathcal{O}(\varepsilon^4)$ term is bounded by $C(\theta,\phi)\varepsilon^4$. In particular, if $\mathbf{r}_0 = \mathbf{0}$, $r_\omega = 0$ and \eqref{eq:mean_u2} holds, then $\mathbf{M} = \nabla_x q$ for some scalar $q$, and
\begin{equation}
\label{eq:consistency_grad}
\mathbf{R}_q^\varepsilon = \varepsilon^2\,\nabla_x Q + \mathcal{O}(\varepsilon^4), \qquad Q := \rho_0\, q + \tfrac{1}{2}p''(\rho_0)\,\rho_2^2, \qquad \text{so that} \quad \operatorname{curl}\mathbf{R}_q^\varepsilon = \mathcal{O}(\varepsilon^4).
\end{equation}
\end{proposition}
\begin{proof}
Since $\rho_2\nabla_x p_2 = \nabla_x(p_2^2)/(2c_0^2)$ by \eqref{eq:eos2}, its curl vanishes and $\operatorname{curl}\mathbf{M}$ equals the left-hand side of \eqref{eq:vorticity_closure} by \Cref{lem:vort_advection}, i.e.\ $\operatorname{curl}\mathbf{M} = r_\omega$. Inserting \eqref{eq:reconstruction} into \eqref{eq:mass}, we obtain
\begin{equation*}
R_m^\varepsilon = \rho_0\operatorname{div}_x\mathbf{u}_0 + \varepsilon^2\big(\partial_t\rho_2 + \rho_0\operatorname{div}_x\mathbf{u}_2 + \operatorname{div}_x(\rho_2\mathbf{u}_0)\big) + \varepsilon^4\operatorname{div}_x(\rho_2\mathbf{u}_2).
\end{equation*}
The first term vanishes by \Cref{prop:ap}, and the second by \eqref{eq:poisson_u2cf}, which the architecture solves exactly; this gives \eqref{eq:consistency_mass}. For the momentum equation, a Taylor expansion of the pressure law gives $\varepsilon^{-2}\nabla_x p(\rho_\varepsilon) = p'(\rho_\varepsilon)\nabla_x\rho_2 = \nabla_x p_2 + \frac{\varepsilon^2}{2}p''(\rho_0)\nabla_x(\rho_2^2) + \mathcal{O}(\varepsilon^4)$. The $\mathcal{O}(1)$ terms of $\mathbf{R}_q^\varepsilon$ are $\rho_0(\partial_t\mathbf{u}_0 + \operatorname{div}_x(\mathbf{u}_0\otimes\mathbf{u}_0)) + \nabla_x p_2 = \rho_0\mathbf{r}_0$, since $\operatorname{div}_x\mathbf{u}_0 = 0$. Expanding the $\mathcal{O}(\varepsilon^2)$ terms $\partial_t(\rho_0\mathbf{u}_2 + \rho_2\mathbf{u}_0) + \operatorname{div}_x\big(\rho_0(\mathbf{u}_0\otimes\mathbf{u}_2 + \mathbf{u}_2\otimes\mathbf{u}_0) + \rho_2\mathbf{u}_0\otimes\mathbf{u}_0\big) + \frac{1}{2}p''(\rho_0)\nabla_x(\rho_2^2)$ by the product rule, we obtain
\begin{multline*}
\rho_0\Big(\partial_t\mathbf{u}_2 + (\mathbf{u}_0\cdot\nabla_x)\mathbf{u}_2 + (\mathbf{u}_2\cdot\nabla_x)\mathbf{u}_0\Big) + \rho_2\big(\partial_t\mathbf{u}_0 + (\mathbf{u}_0\cdot\nabla_x)\mathbf{u}_0\big) \\
+ \mathbf{u}_0\big(\partial_t\rho_2 + \rho_0\operatorname{div}_x\mathbf{u}_2 + \operatorname{div}_x(\rho_2\mathbf{u}_0)\big) + \tfrac{1}{2}p''(\rho_0)\nabla_x(\rho_2^2).
\end{multline*}
The third term vanishes by \eqref{eq:poisson_u2cf}, and the second equals $\rho_2\mathbf{r}_0 - \rho_2\nabla_x p_2/\rho_0$; collecting terms gives \eqref{eq:consistency_mom}. The remaining terms are of order $\varepsilon^4$ and are bounded by $C(\theta,\phi)\varepsilon^4$, by the boundedness of all fields established in the proof of \Cref{prop:ap}. Finally, if $r_\omega = 0$, then $\operatorname{curl}\mathbf{M} = 0$; moreover, $\langle\mathbf{M}\rangle = \frac{d\bar{\mathbf{u}}_2}{dt} - \langle\mathbf{u}_0\operatorname{div}_x\mathbf{u}_2\rangle$ by the same computation as in the proof of \Cref{lem:vort_closure}, which vanishes under \eqref{eq:mean_u2}. A curl-free vector field with zero mean on the periodic domain is a gradient, $\mathbf{M} = \nabla_x q$, and \eqref{eq:consistency_grad} follows from \eqref{eq:consistency_mom} with $\mathbf{r}_0 = \mathbf{0}$.

\end{proof}

\Cref{prop:consistency} quantifies how well the reconstruction approximates the compressible system: the mass equation is satisfied up to $\mathcal{O}(\varepsilon^4)$, and the momentum equation up to the training residuals $\mathbf{r}_0$, $r_\omega$ and a remaining $\mathcal{O}(\varepsilon^2)$ gradient. The latter would be balanced by the $\mathcal{O}(\varepsilon^4)$ pressure $p_4$ in an expansion carried to higher order (cf.\ \eqref{eq:mom_eps2}); since a gradient produces no vorticity, it does not affect the vortical dynamics, and $\operatorname{curl}\mathbf{R}_q^\varepsilon = \mathcal{O}(\varepsilon^4)$.

\Cref{prop:ap} is not affected by the dealiasing, since the projection $\Pi$, the reconstruction \eqref{eq:reconstruction} and the equation of state involve no products of fields. In \Cref{prop:consistency}, the proof uses the product rule. A dealiased product of two fields satisfies the product rule exactly, since the truncation to $|k_x|,|k_y|\le N/3$ commutes with differentiation and removes the aliased modes. Hence, if the residuals $R_m^\varepsilon$ and $\mathbf{R}_q^\varepsilon$ are evaluated with the same dealiased products as in training, $\operatorname{curl}\mathbf{M} = r_\omega$ and \eqref{eq:consistency_mass} hold exactly for the discrete fields; with exact products instead, \eqref{eq:consistency_mass} holds up to $\varepsilon^2\operatorname{div}_x$ of the truncated part of $\rho_2\mathbf{u}_0$ in \eqref{eq:poisson_u2cf}. In \eqref{eq:consistency_mom}, products of three fields occur, for which repeated dealiasing is not associative; in our computations, the resulting discrepancy at $\mathcal{O}(\varepsilon^2)$ remained below $10^{-4}$ relative to $\mathbf{M}$, also for fields with a substantial part of their energy beyond the truncation wavenumber. \Cref{prop:ap} is validated in the case studies that follow (\Cref{sec:tg,sec:kh-ap-validation}).

\subsection{Loss function and training}
\label{sec:loss_training}
The trainable parameters $\theta, \phi$ are optimised against the physics loss
\begin{equation}
\label{eq:loss_phys}
\mathcal{L}_{\text{phys}} = \mathcal{L}_{\text{mom}} + w_{\text{ic},u_0}\mathcal{L}_{\text{ic},u_0} + w_{\text{vort}}\mathcal{L}_{\text{vort}} + w_{\text{mean}}\mathcal{L}_{\text{mean}} + w_{\text{ic},u_2}\mathcal{L}_{\text{ic},u_2},
\end{equation}
to which a data term is added where reference data are used (\Cref{sec:kh}). Here, $\mathcal{L}_{\text{mom}}$ and $\mathcal{L}_{\text{vort}}$ are the mean-squared residuals of \eqref{eq:u0_mom} and of the vorticity closure \eqref{eq:vorticity_closure}, $\mathcal{L}_{\text{mean}}$ is the squared residual of the mean equation \eqref{eq:mean_u2}, $\mathcal{L}_{\text{ic},u_0}$ is the mean-squared mismatch between $\mathbf{u}_0(\cdot,0)$ and the prescribed initial velocity, and $\mathcal{L}_{\text{ic},u_2}$ is the mean-squared value of $\mathbf{u}_2^{\mathrm{sol}}(\cdot,0)$, whose initial value we take to be zero in both case studies. No initial-condition term is needed for $\rho_2$, $p_2$ and $\mathbf{u}_2^{\mathrm{cf}}$, since they are computed from $\mathbf{u}_0$ by the closure of \Cref{sec:elliptic_closure}. All residuals are evaluated on the $N\times N$ grid at a batch of collocation times, and the time derivatives are computed exactly by automatic differentiation with respect to $t$. The weights $w$ are adaptively rebalanced during training against the gradient norm of $\mathcal{L}_{\text{mom}}$, following the gradient-norm-based adaptive weighting of \cite{pinn_failure_2}. Training proceeds in two phases: Adam with a time-domain curriculum and causal weighting \cite{wang_causality}, followed by L-BFGS fine-tuning. The Adam phase draws new collocation times in every epoch, so that the loss value at a given epoch is noisy; the L-BFGS phase uses fixed collocation times, so that its loss values are a more reliable measure of how well the trained networks satisfy each term. The parameters of the networks and of the training are listed in \Cref{tab:hyperparameters}.

The training respects the one-way coupling of the hierarchy in \Cref{tab:hierarchy}: $\mathbf{u}_0$ does not depend on $\mathbf{u}_2$, whereas the closure equations for $\mathbf{u}_2$ contain $\mathbf{u}_0$ as a coefficient. Accordingly, the parameters $\theta$ are trained only on the terms for $\mathbf{u}_0$ (the momentum residual, its initial condition and, where used, the data term), and the parameters $\phi$ only on the closure terms (the vorticity-closure residual, the residual of the mean equation \eqref{eq:mean_u2} and the initial condition of $\mathbf{u}_2^{\mathrm{sol}}$). In the closure terms, $\mathbf{u}_0$ is evaluated with the current parameters $\theta$, but no gradient with respect to $\theta$ is propagated. Without this separation, the closure residuals can be reduced by changing $\mathbf{u}_0$ instead of $\mathbf{u}_2^{\mathrm{sol}}$.

\begin{figure}[h!]
\centering
\resizebox{\textwidth}{!}{%
\begin{tikzpicture}[
    box/.style={draw=black, line width=1pt, rounded corners, minimum height=10mm, minimum width=22mm, align=center, font=\Large, inner sep=3pt},
    net/.style={box, fill=blue!65, text=white, font=\Large\bfseries},
    exact/.style={box, fill=orange!75, text=black, font=\Large\bfseries},
    const/.style={draw=black, line width=1pt, fill=yellow!55, minimum height=8mm, minimum width=10mm, align=center, font=\large\bfseries, inner sep=2pt},
    recon/.style={box, fill=teal!35, text=black, minimum width=28cm, minimum height=13mm, font=\Large\bfseries},
    sum/.style={draw=black, line width=1pt, fill=red!70, circle, minimum size=8mm, inner sep=0pt, font=\Large\bfseries, text=white},
    arr/.style={-{Stealth[length=3mm,width=2.5mm]}, line width=1.2pt}
]

\node[net, minimum width=10mm, minimum height=6mm] (leg1) at (0,9.2) {};
\node[right=2mm of leg1, font=\Large, anchor=west] {learned (network)};
\node[exact, minimum width=10mm, minimum height=6mm, right=55mm of leg1] (leg2) {};
\node[right=2mm of leg2, font=\Large, anchor=west] {exact closure (not learned)};

\node[net] (Ntheta) at (0,6.5) {$\mathcal{N}_\theta(\mathbf{x},t)$};
\node[net] (Pi1) at (3.2,6.5) {$\Pi$};
\node[net] (u0) at (6.0,6.5) {$\mathbf{u}_0$};
\draw[arr] (Ntheta) -- (Pi1);
\draw[arr] (Pi1) -- (u0);

\node[net] (Nphi) at (0,4.8) {$\mathcal{N}_\phi(\mathbf{x},t)$};
\node[net] (Pi2) at (3.2,4.8) {$\Pi$};
\node[net] (u2sol) at (6.0,4.8) {$\mathbf{u}_2^{\mathrm{sol}}$};
\draw[arr] (Nphi) -- (Pi2);
\draw[arr] (Pi2) -- (u2sol);

\node[exact] (quad) at (0,2.7) {$(\mathbf{u}_0\cdot\nabla_x)\mathbf{u}_0$ \\ \large(dealiased)};
\node[exact] (poissonp) at (3.6,2.7) {Poisson\\solve \eqref{eq:poisson}};
\node[const] (rho0a) at (3.6,0.9) {$\rho_0$};
\node[exact] (p2) at (6.6,2.7) {$p_2$};
\node[exact] (eos) at (9.4,2.7) {EOS};
\node[exact] (rho2) at (12.2,2.7) {$\rho_2$};
\draw[arr] (quad) -- (poissonp);
\draw[arr] (rho0a) -- (poissonp);
\draw[arr] (poissonp) -- (p2);
\draw[arr] (p2) -- (eos);
\draw[arr] (eos) -- (rho2);
\draw[arr] (u0) -- (6.0,5.65) -- (-1.8,5.65) -- (-1.8,2.7) -- (quad.west);

\node[exact, minimum width=28mm] (poissonchi) at (12.2,-1.6) {Poisson \\ solve ($\chi$) \eqref{eq:poisson_u2cf} \\ \large(with $\partial_t\rho_2$ by AD)};
\node[const] (rho0b) at (12.2,-3.75) {$\rho_0$};
\node[exact] (u2cf) at (17.0,-1.6) {$\mathbf{u}_2^{\mathrm{cf}}=\nabla_x\chi$};

\draw[arr] (rho2) -- (poissonchi);
\draw[arr] (rho0b) -- (poissonchi);
\draw[arr] (poissonchi) -- (u2cf);
\draw[arr] (u0) -- (6.0,7.7) -- (-3.5,7.7) -- (-3.5,-1.6) -- (poissonchi.west);

\node[sum] (sumnode) at (20.4,2.7) {$+$};
\node[net] (u2) at (22.6,2.7) {$\mathbf{u}_2$};
\draw[arr] (u2cf) -- (20.4,-1.6) -- (sumnode.south);
\draw[arr] (u2sol) -- (u2sol -| 20.4,4.8) -- (sumnode.north);
\draw[arr] (sumnode) -- (u2);

\node[recon] (recon) at (11.3,-5.6) {$\rho = \rho_0 + \varepsilon^2\rho_2, \quad \mathbf{u} = \mathbf{u}_0 + \varepsilon^2\mathbf{u}_2, \quad p = p_0 + \varepsilon^2 p_2$};
\draw[arr] (u0) -- (6.0,8.6) -- (-5.2,8.6) -- (-5.2,-5.6) -- (-2.7,-5.6);
\draw[arr] (p2) -- (6.6,-4.95);
\draw[arr] (rho2) -- (14.6,2.7) -- (14.6,-4.95);
\draw[arr] (u2) -- (22.6,-4.95);
\end{tikzpicture}%
}
\caption{AP-PINN architecture. $\rho_0$ (yellow) is the constant background density, shown explicitly where it enters each elliptic solve's right-hand side. The bottom (teal) box is the final reconstruction of the physical fields $(\rho,\mathbf{u},p)$ from $\mathbf{u}_0$, $\mathbf{u}_2$, $p_2$, $\rho_2$; all four arrows point into it, since it is the architecture's final output. The time derivative $\partial_t\rho_2$ in the right-hand side of \eqref{eq:poisson_u2cf} is computed by automatic differentiation (AD) with respect to $t$.}
\label{fig:architecture}
\end{figure}
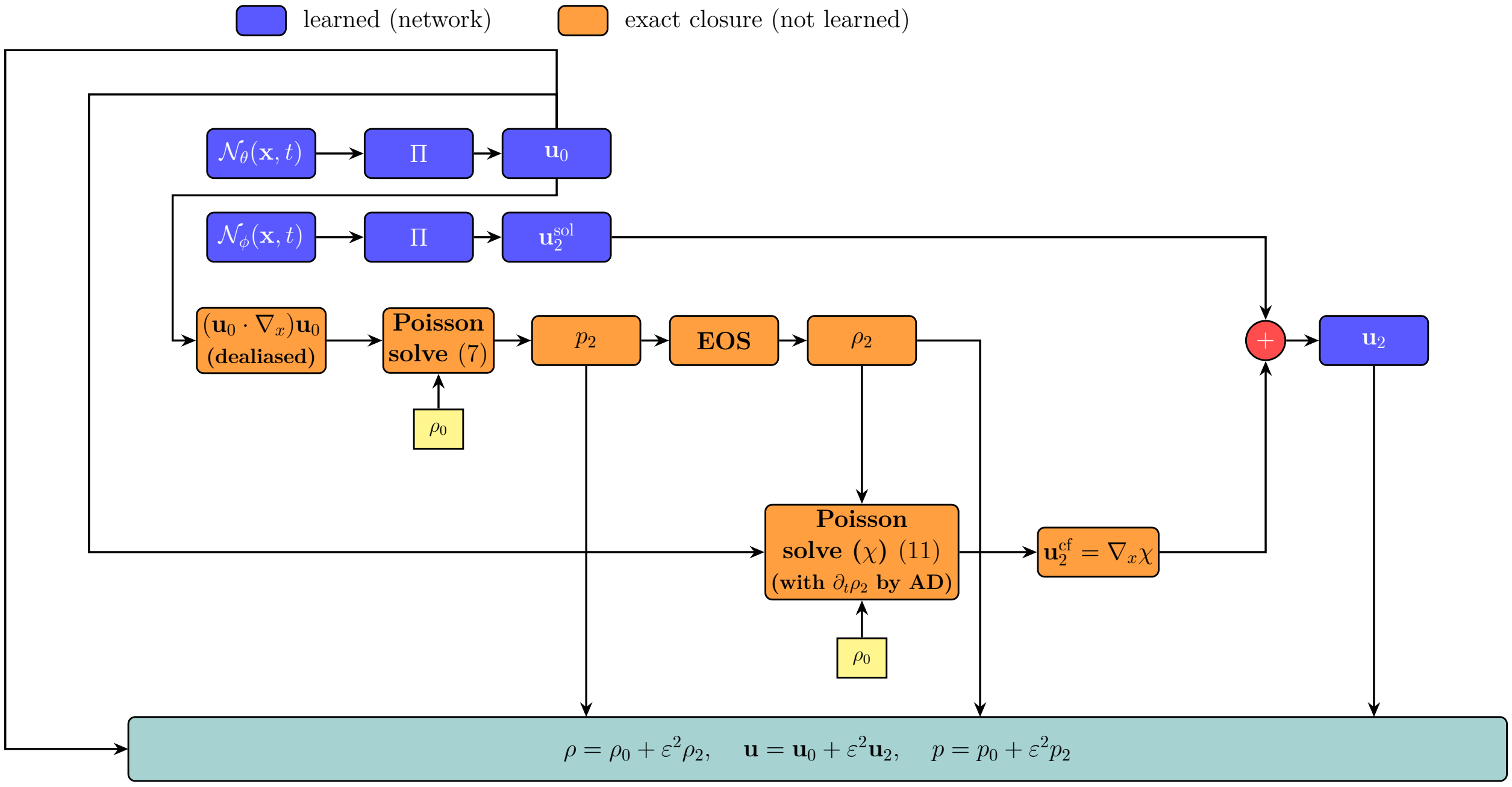

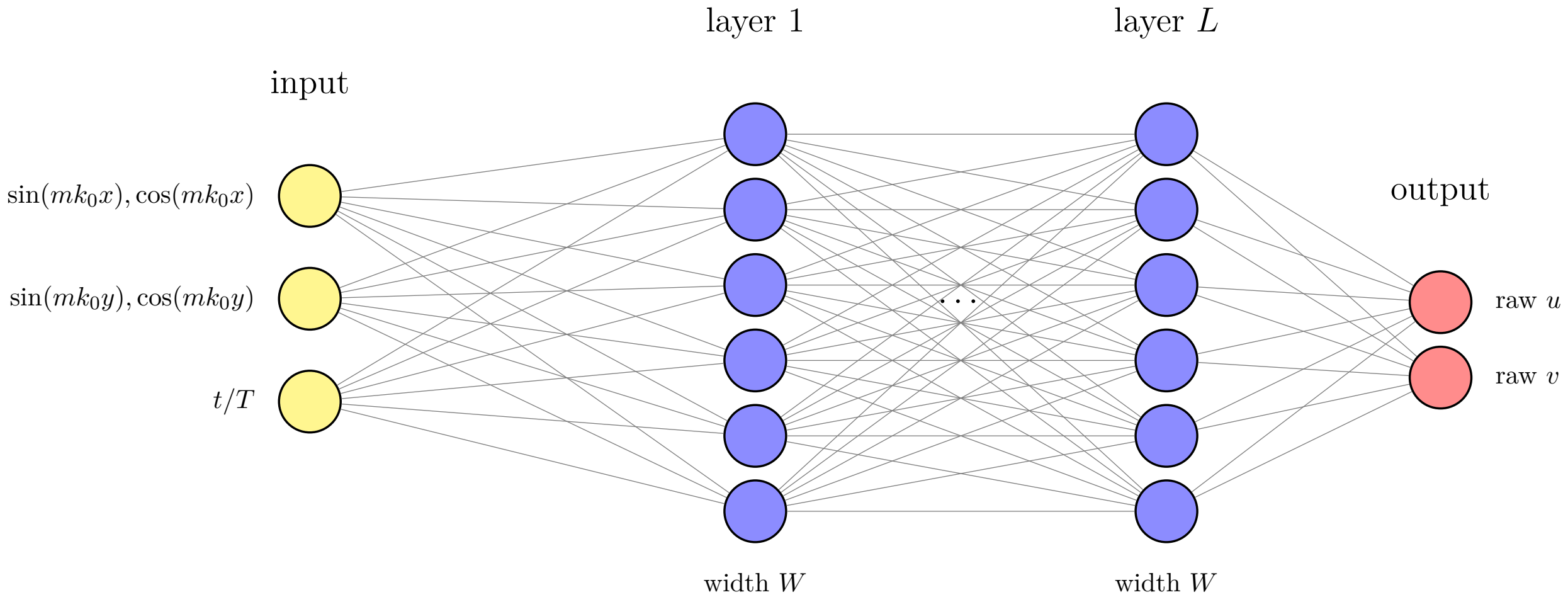
\begin{figure}[h!]
\centering
\resizebox{\textwidth}{!}{%
\begin{tikzpicture}[
    neuron/.style={draw=black, line width=0.9pt, circle, minimum size=9mm, fill=blue!45},
    inputneuron/.style={neuron, fill=yellow!55},
    outputneuron/.style={neuron, fill=red!45},
    conn/.style={-, line width=0.35pt, gray},
    lbl/.style={font=\Large},
    smalllbl/.style={font=\normalsize}
]

\foreach \i/\lblname in {1/{$\sin(mk_0 x), \cos(mk_0 x)$},2/{$\sin(mk_0 y), \cos(mk_0 y)$},3/{$t/T$}} {
    \node[inputneuron] (in-\i) at (0, -\i*1.5) {};
    \node[left=2mm of in-\i, anchor=east, smalllbl] {\lblname};
}
\node[lbl, above=8mm of in-1] {input};

\foreach \i in {1,...,6} {
    \node[neuron] (h1-\i) at (6.5, -\i*1.1+0.5) {};
}
\node[lbl, above=8mm of h1-1] {layer 1};
\node[smalllbl, below=3mm of h1-6] {width $W$};

\node[lbl] at (9.5, -3.05) {$\cdots$};

\foreach \i in {1,...,6} {
    \node[neuron] (h2-\i) at (12.5, -\i*1.1+0.5) {};
}
\node[lbl, above=8mm of h2-1] {layer $L$};
\node[smalllbl, below=3mm of h2-6] {width $W$};

\node[outputneuron] (out-1) at (16.5, -3.05) {};
\node[outputneuron] (out-2) at (16.5, -4.15) {};
\node[right=2mm of out-1, anchor=west, smalllbl] {raw $u$};
\node[right=2mm of out-2, anchor=west, smalllbl] {raw $v$};
\node[lbl, above=8mm of out-1] {output};

\foreach \i in {1,...,3} {
    \foreach \j in {1,...,6} {
        \draw[conn] (in-\i) -- (h1-\j);
    }
}
\foreach \i in {1,...,6} {
    \foreach \j in {1,...,6} {
        \draw[conn] (h1-\i) -- (h2-\j);
    }
}
\foreach \i in {1,...,6} {
    \foreach \j in {1,2} {
        \draw[conn] (h2-\i) -- (out-\j);
    }
}

\end{tikzpicture}%
}
\caption{Multilayer perceptron structure of $\mathcal{N}_\theta$ and $\mathcal{N}_\phi$: the periodic Fourier features $\sin(mk_0 x)$, $\cos(mk_0 x)$, $\sin(mk_0 y)$, $\cos(mk_0 y)$, $m = 1,\dots,K$, with $k_0 = 2\pi/L_x$, and the scaled time $t/T$ feed $L$ fully connected hidden layers of width $W$ with $\tanh$ activation, followed by a linear output layer (shown schematically with six neurons per hidden layer). Both networks share this template, with $(W,L) = (64,4)$ for $\mathcal{N}_\theta$ and $(W,L) = (24,2)$ for $\mathcal{N}_\phi$ in the main runs (\Cref{tab:hyperparameters}); smaller and larger networks are considered in \Cref{sec:convergence}. The two-component output is projected by $\Pi$ to give $\mathbf{u}_0$ (from $\mathcal{N}_\theta$) or $\mathbf{u}_2^{\mathrm{sol}}$ (from $\mathcal{N}_\phi$).}
\label{fig:mlp}
\end{figure}

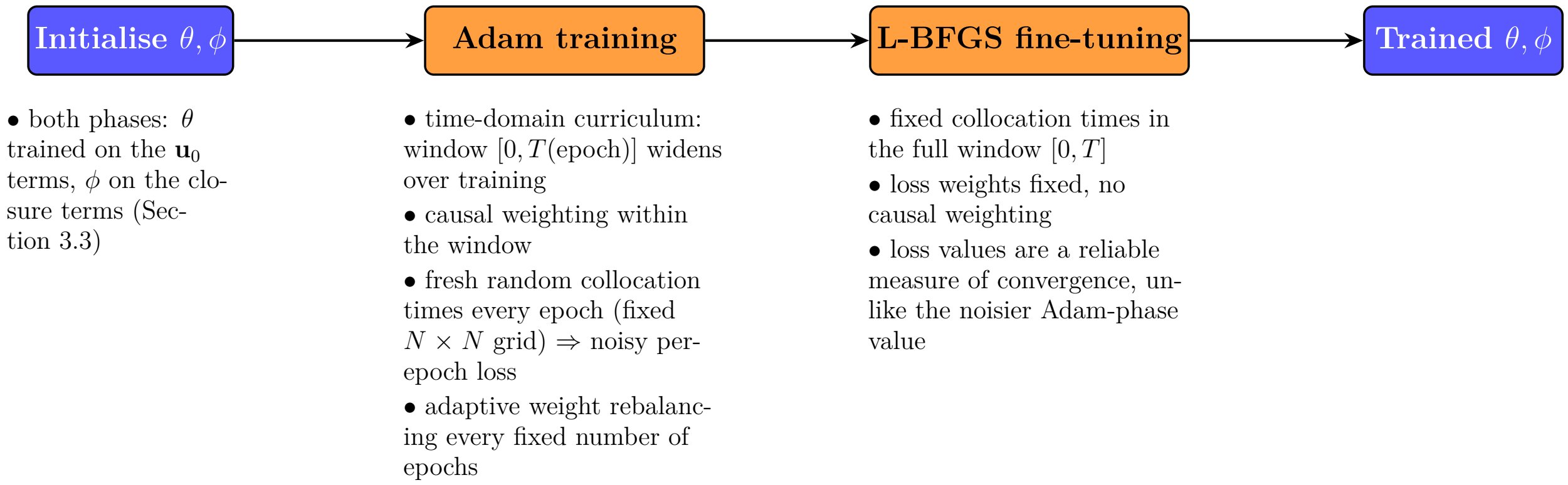
\begin{figure}[h!]
\centering
\resizebox{\textwidth}{!}{%
\begin{tikzpicture}[
    box/.style={draw=black, line width=1pt, rounded corners, minimum height=11mm, align=center, font=\Large\bfseries, inner sep=3pt},
    stage/.style={box, fill=orange!75, text=black, minimum width=45mm},
    init/.style={box, fill=blue!65, text=white, minimum width=32mm},
    arr/.style={-{Stealth[length=3mm,width=2.5mm]}, line width=1.2pt},
    note/.style={font=\large, align=left, text width=52mm}
]
\node[init] (init) at (0,0) {Initialise $\theta,\phi$};
\node[stage] (adam) at (7,0) {Adam training};
\node[stage] (lbfgs) at (14.5,0) {L-BFGS fine-tuning};
\node[init] (trained) at (21.5,0) {Trained $\theta,\phi$};
\draw[arr] (init) -- (adam);
\draw[arr] (adam) -- (lbfgs);
\draw[arr] (lbfgs) -- (trained);
\node[note, below=4mm of adam] {
$\bullet$ time-domain curriculum: window $[0,T(\text{epoch})]$ widens over training \\[2pt]
$\bullet$ causal weighting within the window \\[2pt]
$\bullet$ fresh random collocation times every epoch (fixed $N\times N$ grid) $\Rightarrow$ noisy per-epoch loss \\[2pt]
$\bullet$ adaptive weight rebalancing every fixed number of epochs
};
\node[note, below=4mm of init, text width=40mm] {
$\bullet$ both phases: $\theta$ trained on the $\mathbf{u}_0$ terms, $\phi$ on the closure terms (\Cref{sec:loss_training})
};
\node[note, below=4mm of lbfgs] {
$\bullet$ fixed collocation times in the full window $[0,T]$ \\[2pt]
$\bullet$ loss weights fixed, no causal weighting \\[2pt]
$\bullet$ loss values are a reliable measure of convergence, unlike the noisier Adam-phase value
};
\end{tikzpicture}%
}
\caption{Two-phase training procedure: Adam with a time-domain curriculum and causal weighting, followed by L-BFGS fine-tuning at fixed collocation times. In both phases, the parameters $\theta$ and $\phi$ are trained along the one-way coupling of the hierarchy.}
\label{fig:training}
\end{figure}

\Cref{fig:architecture} shows the architecture end to end: the two networks $\mathcal{N}_\theta$, $\mathcal{N}_\phi$ and the divergence-free projection $\Pi$ (blue, learned), against the elliptic solve and equation-of-state closure that follows (orange, exact given $\mathbf{u}_0$, not learned), ending in the reconstruction of the physical fields $(\rho,\mathbf{u},p)$. \Cref{fig:mlp} shows the internal multilayer perceptron structure of $\mathcal{N}_\theta$ and $\mathcal{N}_\phi$. \Cref{fig:training} shows the two-phase training procedure.

\section{Case study I: Taylor--Green vortex}
\label{sec:tg}

In this section, we apply the AP-PINN to the Taylor--Green vortex, for which the leading-order solution and its $\mathcal{O}(\varepsilon^2)$ density correction are known in closed form. This allows us to measure the error of the trained networks directly, to validate \Cref{prop:ap} numerically, and to compare the AP-PINN with standard (vanilla) PINN formulations of the compressible and incompressible equations over several orders of magnitude of $\varepsilon$.

\subsection{Setup}
\label{sec:tg_setup}
We take $\Omega = [0, L_x) \times [0, L_y)$ with periodic boundary conditions in both directions, $L_x = L_y = 1$, and the parameters $\rho_0 = 1$, $\gamma = 1.4$, $\kappa = 1$ in $p(\rho) = \kappa\rho^\gamma$, so that $c_0^2 = 1.4$. The Taylor--Green vortex \cite{taylor_green_orig,brachet_tg}
\begin{equation}
\label{eq:tg_u0}
\mathbf{u}_0(\mathbf{x}) = \big(\cos(k_0 x)\sin(k_0 y),\ -\sin(k_0 x)\cos(k_0 y)\big), \qquad k_0 = \frac{2\pi}{L_x},
\end{equation}
is a steady solution of the incompressible Euler equations \eqref{eq:u0_div}--\eqref{eq:u0_mom}. Indeed, $\operatorname{div}_x \mathbf{u}_0 = 0$, and the convective term $(\mathbf{u}_0\cdot\nabla_x)\mathbf{u}_0 = -\frac{k_0}{2}\big(\sin(2k_0x),\ \sin(2k_0y)\big)$ is balanced by $\nabla_x p_2/\rho_0$, with
\begin{equation}
\label{eq:tg_pressure}
p_2(\mathbf{x}) = -\frac{\rho_0}{4}\big(\cos(2k_0x) + \cos(2k_0y)\big), \qquad \rho_2 = \frac{p_2}{c_0^2},
\end{equation}
which is the solution of \eqref{eq:poisson}--\eqref{eq:mean_p2}. Since $\rho_2$ does not depend on time and $\operatorname{div}_x\mathbf{u}_0 = 0$, the $\mathcal{O}(\varepsilon^2)$ mass equation \eqref{eq:rho2_evolution} gives the divergence of the velocity correction in closed form,
\begin{equation}
\label{eq:tg_div_u2}
\operatorname{div}_x\mathbf{u}_2 = -\frac{1}{\rho_0}\,\mathbf{u}_0\cdot\nabla_x\rho_2 = -\frac{k_0}{c_0^2}\,\sin(k_0x)\sin(k_0y)\big(\cos^2(k_0x)-\cos^2(k_0y)\big).
\end{equation}
Its maximum modulus over $\Omega$ is $\frac{4\pi}{3\sqrt{3}\,c_0^2}\approx 1.7274$; on the $32\times 32$ grid used below, the maximum over the grid points is $1.7238$. 
Hence, the Taylor--Green vortex provides exact values for $\mathbf{u}_0$, $p_2$, $\rho_2$ and $\operatorname{div}_x\mathbf{u}_2$, against which the trained networks can be compared. Let us note that the initial data \eqref{eq:tg_u0}--\eqref{eq:tg_pressure} satisfy (C1) and (C2), and that (C3) holds for a velocity correction with the divergence \eqref{eq:tg_div_u2}, which the AP-PINN satisfies by construction.

We train on $t \in [0,T]$ with $T = 10$, although $\mathbf{u}_0$ is steady. This tests whether the networks learn to keep the solution constant over a long time interval, rather than only reproducing the initial condition. The AP-PINN is set up exactly as in \Cref{sec:architecture}, with no data: it is trained on the physics loss $\mathcal{L}_{\text{phys}}$ of \eqref{eq:loss_phys}, with the initial velocity \eqref{eq:tg_u0}, on the $N\times N$ collocation grid with $N=32$, following the two-phase procedure of \Cref{sec:loss_training}. All parameters of the networks and of the training are listed in \Cref{tab:hyperparameters}.

\begin{table}[h!]
\centering
\small
\begin{tabular}{@{}lp{0.68\textwidth}@{}}
\toprule
quantity & value \\
\midrule
$\mathcal{N}_\theta$ (width $\times$ hidden layers) & $64\times 4$, $\tanh$ activation \\
$\mathcal{N}_\phi$ (width $\times$ hidden layers) & $24\times 2$, $\tanh$ activation \\
vanilla PINNs & one network, $64\times 4$ (width $\times$ hidden layers), $\tanh$ activation, three outputs \\
input features & $\sin(mk_0 x),\cos(mk_0 x),\sin(mk_0 y),\cos(mk_0 y)$, $m=1,\dots,4$, and $t/T$ \\
trainable parameters & $14\,844$ (AP-PINN), $13\,827$ (vanilla PINNs) \\
collocation grid & $N\times N$, $N = 32$, dealiased products (2/3 rule) \\
Adam & $8000$ epochs, constant learning rate $10^{-3}$, gradient clipping at norm $5$ \\
collocation times per epoch & $8$, one uniformly drawn time in each of $8$ equal subintervals of $[0,\tau]$ \\
time curriculum & window $[0,\tau]$ widened linearly from $T/10$ to $T$ over the first $4000$ epochs \\
causal weighting & weights $\exp(-\eta \times$ cumulative momentum residual of earlier times$)$, applied to all residual terms, not to the initial-condition and data terms, $\eta$ raised linearly from $0$ to $1$ with the window \\
adaptive weights & initial value $10$; every $250$ epochs, ratio of gradient norms of $\mathcal{L}_{\text{mom}}$ and the term, smoothing $0.9$, cap $2000$; not increased once the term is below $10^{-4}$ \\
L-BFGS & at most $500$ iterations, history $20$, strong Wolfe line search, weights fixed, $16$ fixed collocation times drawn uniformly in $[0,T]$, no curriculum or causal weighting \\
seeds & $3$ (AP-PINN, Taylor--Green), $2$ (all other runs) \\
\bottomrule
\end{tabular}
\caption{Network and training parameters, common to all runs of \Cref{sec:tg,sec:kh} unless stated otherwise. Here $k_0 = 2\pi/L_x$.}
\label{tab:hyperparameters}
\end{table}

\paragraph{Vanilla PINNs.} For comparison with the AP-PINN, we train three standard (vanilla) PINN formulations, with the same network template (a single network with three outputs), the same collocation grid and the same training procedure and budget as the AP-PINN:
\begin{itemize}
\item[(V1)] the compressible system \eqref{eq:mass}--\eqref{eq:mom} in the variables $(\rho,\mathbf{u})$, with mass and momentum residuals, where the network outputs $\rho-\rho_0$ and $\mathbf{u}$;
\item[(V2)] the incompressible system \eqref{eq:u0_div}--\eqref{eq:u0_mom} in the variables $(\mathbf{u}_0, p_2)$, with the divergence constraint imposed by a penalty term;
\item[(V3)] the compressible system in the rescaled variables $(r,\mathbf{u})$ with $\rho = \rho_0 + \varepsilon^2 r$, so that the network output $r$ is of order one for all $\varepsilon$.
\end{itemize}
V1 and V3 depend on $\varepsilon$ and are trained separately at each of $\varepsilon \in \{0.1, 0.01, 0.001\}$. V2 does not depend on $\varepsilon$; as for the AP-PINN, a single trained network is evaluated at every $\varepsilon$, with $\rho = \rho_0 + \varepsilon^2 p_2/c_0^2$ and $\mathbf{u}$ taken from the network.

For each method, we denote by $\rho$ and $\mathbf{u}$ the density and velocity at a given $\varepsilon$; for the AP-PINN, these are $\rho_\varepsilon$ and $\mathbf{u}_\varepsilon$ of \eqref{eq:reconstruction}. Unless stated otherwise, all errors below are relative discrete $L^2$ errors $\|e\|_2/\|f\|_2$ over the $32\times 32$ grid, where $f$ is the exact or reference field and $e$ the deviation from it, evaluated in double precision and averaged over the seeds; the relative $L^\infty$ errors in \Cref{tab:tg_closed_form} are $\max|e|/\max|f|$ over the same grid. 

\subsection{Accuracy of the AP-PINN}
\label{sec:tg_accuracy}
\Cref{fig:loss_histories}(a) shows the loss history of one AP-PINN run. During the Adam phase, after a transient in the first hundred epochs, in which the momentum residual reaches about $0.3$ to $0.5$, it decreases, with fluctuations as the time window widens, from about $10^{-2}$ to below $10^{-4}$; the subsequent L-BFGS phase ends after $36$ to $577$ function evaluations, depending on the seed, when the change of the loss falls below the tolerance.

\begin{figure}[h!]
\centering
\includegraphics[width=0.5\textwidth]{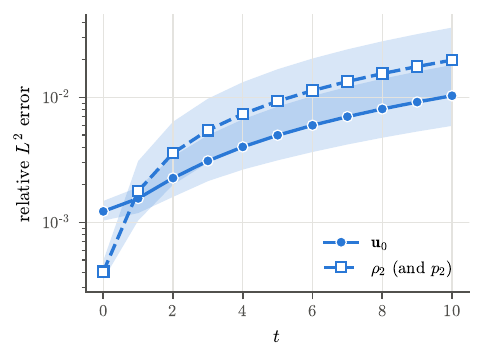}
\caption{Taylor--Green vortex: relative $L^2$ error of $\mathbf{u}_0$ and $\rho_2$ of the AP-PINN against the closed-form solution over time, mean over three seeds (lines) and range over the seeds (bands). Both fields do not depend on $\varepsilon$.}
\label{fig:tg_error_vs_t}
\end{figure}

\Cref{tab:tg_closed_form} and \Cref{fig:tg_error_vs_t} report the errors of $\mathbf{u}_0$ and $\rho_2$ against the closed-form solution. At $t=0$, where the initial-condition loss anchors the network, the error of $\mathbf{u}_0$ is $0.12\%$; it grows approximately linearly in time and reaches $1.03\%$ at $t=10$ (between $0.59\%$ and $1.82\%$ over the three seeds). The density correction $\rho_2$, which is computed from $\mathbf{u}_0$ by the Poisson problem \eqref{eq:poisson}, has an error of $0.04\%$ at $t=0$ and $1.99\%$ at $t=10$. Since the right-hand side of \eqref{eq:poisson} is quadratic in $\mathbf{u}_0$ and contains its derivatives, it is to be expected that the error of $\rho_2$ grows faster than that of $\mathbf{u}_0$. The largest errors occur at late times, which enter the training window of the time curriculum last.

\begin{table}[h!]
\centering
\small
\begin{tabular}{@{}lrrrr@{}}
\toprule
$t$ & \multicolumn{2}{c}{$\mathbf{u}_0$} & \multicolumn{2}{c}{$\rho_2$} \\
 & rel.\ $L^2$ (\%) & rel.\ $L^\infty$ (\%) & rel.\ $L^2$ (\%) & rel.\ $L^\infty$ (\%) \\
\midrule
0 & 0.12 & 0.23 & 0.04 & 0.08 \\
2 & 0.23 & 0.38 & 0.36 & 0.49 \\
4 & 0.40 & 0.58 & 0.74 & 1.00 \\
6 & 0.60 & 0.81 & 1.13 & 1.54 \\
8 & 0.81 & 1.08 & 1.55 & 2.10 \\
10 & 1.03 & 1.36 & 1.99 & 2.69 \\
\bottomrule
\end{tabular}
\caption{Taylor--Green vortex: relative errors (in per cent) of the leading-order velocity $\mathbf{u}_0$ and the density correction $\rho_2$ of the AP-PINN against the closed-form solution, mean over three seeds. Both fields do not depend on $\varepsilon$. Since $p_2=c_0^2\rho_2$, the errors of $p_2$ coincide with those of $\rho_2$.}
\label{tab:tg_closed_form}
\end{table}

\paragraph{The asymptotic-preserving property.} \Cref{tab:tg_ap_validation} reports $\max_{\mathbf{x}}|\operatorname{div}_x\mathbf{u}_\varepsilon(\mathbf{x},t)|/\varepsilon^2$ for $\varepsilon$ from $0.001$ to $0.8$. By \Cref{prop:ap}, this ratio is independent of $\varepsilon$: it equals the maximum of $|\operatorname{div}_x\mathbf{u}_2^{\mathrm{cf}}|$. In double precision, the computed values coincide in all reported digits for all $\varepsilon$. They deviate from the exact value $1.7238$ of \eqref{eq:tg_div_u2} by $0.10\%$ at $t=2$ and $1.1\%$ at $t=10$; this deviation is smaller than the error of $\rho_2$ in \Cref{tab:tg_closed_form} ($0.36\%$ and $1.99\%$), from which $\mathbf{u}_2^{\mathrm{cf}}$ is computed. Hence, the trained AP-PINN represents not only the incompressible limit, but also the $\mathcal{O}(\varepsilon^2)$ compressible correction, uniformly in $\varepsilon$.

\begin{table}[h!]
\centering
\small
\begin{tabular}{@{}lrrrrrr@{}}
\toprule
$t$ & $\varepsilon=0.001$ & $\varepsilon=0.01$ & $\varepsilon=0.1$ & $\varepsilon=0.5$ & $\varepsilon=0.8$ & exact \\
\midrule
2 & 1.7220 & 1.7220 & 1.7220 & 1.7220 & 1.7220 & 1.7238 \\
6 & 1.7144 & 1.7144 & 1.7144 & 1.7144 & 1.7144 & 1.7238 \\
10 & 1.7044 & 1.7044 & 1.7044 & 1.7044 & 1.7044 & 1.7238 \\
\bottomrule
\end{tabular}
\caption{Taylor--Green vortex: $\max_{\mathbf{x}}|\operatorname{div}_x \mathbf{u}_\varepsilon(\mathbf{x},t)|/\varepsilon^2$ of the AP-PINN (one trained network, evaluated at each $\varepsilon$; mean over seeds), and the exact value $\max_{\mathbf{x}}|\operatorname{div}_x \mathbf{u}_2|$ of the closed-form solution over the $32\times 32$ grid.}
\label{tab:tg_ap_validation}
\end{table}

\subsection{Comparison with vanilla PINNs}
\label{sec:tg_vanilla}
\begin{figure}[h!]
\centering
\includegraphics[width=\textwidth]{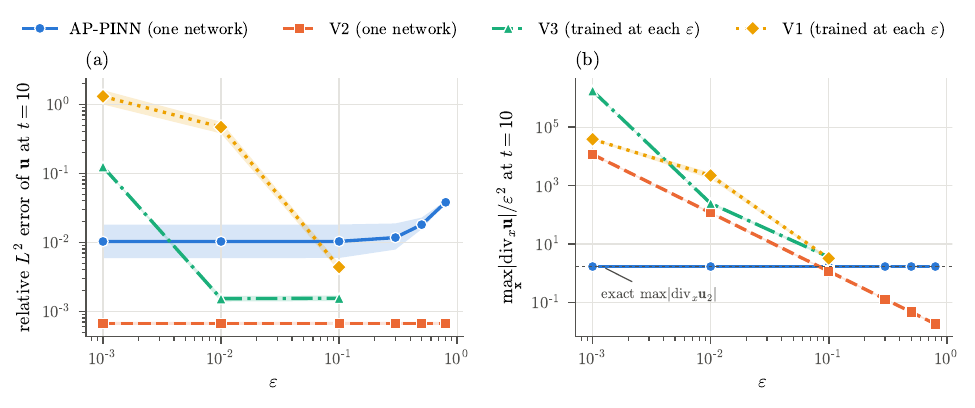}
\caption{Taylor--Green vortex at $t=10$: (a) relative $L^2$ error of the velocity and (b) $\max_{\mathbf{x}}|\operatorname{div}_x\mathbf{u}|/\varepsilon^2$ against $\varepsilon$, for the AP-PINN and the vanilla PINNs V1, V2, V3; mean over seeds (lines) and range over seeds (bands). The AP-PINN and V2 are trained once; V1 and V3 are trained at each $\varepsilon$. The dashed line in (b) is the exact value $1.7238$ of \eqref{eq:tg_div_u2} on the grid.}
\label{fig:tg_eps_comparison}
\end{figure}

\Cref{tab:tg_comparison} and \Cref{fig:tg_eps_comparison} compare the AP-PINN with the vanilla PINNs V1, V2, V3 at $t=10$, the time with the largest errors. We make the following observations.
\begin{itemize}
\item The compressible formulation V1 is accurate at $\varepsilon = 0.1$ ($0.44\%$), but fails for smaller $\varepsilon$: the velocity error is $47\%$ at $\varepsilon = 0.01$ and $130\%$ at $\varepsilon=0.001$. This is consistent with the stiffness of the formulation: the density deviation $\rho-\rho_0$ is of order $\varepsilon^2$, but enters the momentum residual multiplied by $\varepsilon^{-2}$, so that the network has to resolve a small output with a relative accuracy that grows as $\varepsilon\to 0$.
\item The rescaled formulation V3 removes this disparity of scales in the network output and is accurate at $\varepsilon = 0.1$ and $0.01$ ($0.16\%$ and $0.15\%$). At $\varepsilon = 0.001$, however, the error grows to $12.5\%$ for the velocity and $34\%$ for $\rho_2$; here, in the mass residual $\partial_t\rho + \operatorname{div}_x(\rho\mathbf{u}) = \varepsilon^2\partial_t r + \operatorname{div}_x(\rho\mathbf{u})$, the time derivative of the network output enters only with the factor $\varepsilon^2 = 10^{-6}$, so that $\operatorname{div}_x(\rho\mathbf{u})$ has to be resolved to a relative accuracy of this order.
\item The incompressible formulation V2 gives the most accurate velocity and density correction, $0.07\%$ and $0.06\%$ at every $\varepsilon$, more accurate than the AP-PINN by factors of about $15$ and $36$, respectively. Let us note that the Taylor--Green velocity is steady, which makes this case particularly favourable for a formulation that learns $(\mathbf{u}_0,p_2)$ directly. However, V2 does not represent the compressible correction: its divergence is the residual of the penalty term, independent of $\varepsilon$, so that $\max|\operatorname{div}_x\mathbf{u}|/\varepsilon^2$ grows as $\varepsilon^{-2}$, from $1.18$ at $\varepsilon = 0.1$ to $1.18\times 10^4$ at $\varepsilon=0.001$, whereas the exact value is $1.7238 + \mathcal{O}(\varepsilon^2)$.
\item The AP-PINN has the same error, $1.03\%$, at every $\varepsilon\le 0.1$, from a single trained network, and reproduces $\operatorname{div}_x\mathbf{u}_\varepsilon/\varepsilon^2$ at every $\varepsilon$, as discussed above.
\end{itemize}
In summary, among the formulations tested, the AP-PINN is the only one that is uniformly accurate in $\varepsilon$ for both the leading-order solution and the divergence of the compressible correction, at the price of a larger leading-order error than the incompressible formulation on this steady flow. The compressible formulations V1 and V3 have to be retrained for each $\varepsilon$ and deteriorate as $\varepsilon \to 0$, which is the behaviour that motivates asymptotic-preserving methods. The training costs are listed in \Cref{tab:cost}: the median training time of one AP-PINN run is $64$ minutes, about twice that of one V3 run ($29$ minutes), and one AP-PINN run replaces the separate V3 runs at each value of $\varepsilon$.

\begin{table}[h!]
\centering
\small
\begin{tabular}{@{}llrrrl@{}}
\toprule
method & $\varepsilon$ & $\mathbf{u}$ rel.\ $L^2$ (\%) & $\rho_2$ rel.\ $L^2$ (\%) & $\max|\operatorname{div}_x\mathbf{u}|/\varepsilon^2$ & training \\
\midrule
AP-PINN & 0.1 & 1.03 & 1.99 & 1.704 & one network \\
 & 0.01 & 1.03 & 1.99 & 1.704 &  \\
 & 0.001 & 1.03 & 1.99 & 1.704 &  \\
\addlinespace
V2 & 0.1 & 0.07 & 0.06 & 1.176 & one network \\
 & 0.01 & 0.07 & 0.06 & $1.18\times 10^{2}$ &  \\
 & 0.001 & 0.07 & 0.06 & $1.18\times 10^{4}$ &  \\
\addlinespace
V3 & 0.1 & 0.16 & 0.15 & 3.605 & trained at this $\varepsilon$ \\
 & 0.01 & 0.15 & 0.21 & $2.47\times 10^{2}$ &  \\
 & 0.001 & 12.5 & 34.3 & $1.78\times 10^{6}$ &  \\
\addlinespace
V1 & 0.1 & 0.44 & 0.87 & 3.242 & trained at this $\varepsilon$ \\
 & 0.01 & 46.8 & 64.8 & $2.23\times 10^{3}$ &  \\
 & 0.001 & 130.4 & $2.81\times 10^{4}$ & $3.87\times 10^{4}$ &  \\
\bottomrule
\end{tabular}
\caption{Taylor--Green vortex at $t=10$: AP-PINN against the vanilla PINNs V1 (compressible), V2 (incompressible, soft divergence penalty) and V3 (compressible, rescaled density), at the same training budget; mean over three seeds (AP-PINN) and two seeds (vanilla PINNs, at each $\varepsilon$). The errors of $\rho_2$ are computed with the discrete mean of both the computed and the exact field subtracted. The exact value of $\max|\operatorname{div}_x\mathbf{u}|/\varepsilon^2$ is 1.7238 + $\mathcal{O}(\varepsilon^2)$.}
\label{tab:tg_comparison}
\end{table}

\begin{table}[h!]
\centering
\small
\begin{tabular}{@{}lrrrr@{}}
\toprule
method & parameters & runs & median (min) & range (min) \\
\midrule
AP-PINN (TG) & 14\,844 & 3 & 64 & 61--69 \\
AP-PINN + data (KH) & 14\,844 & 2 & 67 & 66--67 \\
AP-PINN, no data (KH) & 14\,844 & 2 & 61 & 61--61 \\
data only (KH) & 13\,762 & 2 & 48 & 48--49 \\
V1, each $\varepsilon$ (TG) & 13\,827 & 6 & 33 & 25--71 \\
V2 (TG) & 13\,827 & 2 & 23 & 22--23 \\
V3, each $\varepsilon$ (TG) & 13\,827 & 6 & 29 & 28--90 \\
V2 + data (KH) & 13\,827 & 2 & 25 & 23--27 \\
V2, no data (KH) & 13\,827 & 2 & 21 & 19--24 \\
V3 + data (KH) & 13\,827 & 2 & 30 & 29--31 \\
\bottomrule
\end{tabular}
\caption{Trainable parameters and wall-clock training time (8000 Adam epochs and at most 500 L-BFGS iterations) at the network sizes of \Cref{tab:hyperparameters} on one CPU, with up to three runs in parallel and two threads per run. The times of runs with the same configuration differ by up to a factor of 1.4. For V1 and V3, the runs at all three values of $\varepsilon$ are pooled, and their times differ by up to a factor of 3.2. The training times of the runs of \Cref{sec:convergence} are given in \Cref{tab:kh_convergence} and in the text.}
\label{tab:cost}
\end{table}

\section{Case study II: Kelvin--Helmholtz instability}
\label{sec:kh}

In this section, we consider a double shear layer which rolls up into vortices by the Kelvin--Helmholtz instability. In contrast to \Cref{sec:tg}, the flow is time-dependent and no closed-form solution is known, so that we compare with reference solutions of a classical asymptotic-preserving finite-volume scheme from \cite{anandan_apes}. We will see that this case is considerably harder for physics-informed training: neither the AP-PINN nor a vanilla PINN reproduces the roll-up from the residuals alone, and a few reference snapshots are needed as data. We therefore study how much the asymptotic-preserving structure adds to such data, by comparing with a network trained on the data alone and with vanilla PINNs trained on the same data.

\subsection{Setup}
\label{sec:kh_setup}
We take the same domain, boundary conditions and parameters as in \Cref{sec:tg}. The initial velocity is the smooth double shear layer of \cite{bell_colella_glaz},
\begin{equation}
\label{eq:kh_ic}
\mathbf{u}_0(\mathbf{x},0) = \big(U(y),\ A\sin(2\pi x)\big), \qquad U(y) = U_s \tanh\!\left(\frac{y-0.25}{\delta}\right) - U_s \tanh\!\left(\frac{y-0.75}{\delta}\right) - U_s,
\end{equation}
with interface thickness $\delta = 0.05$, shear amplitude $U_s = 0.5$ and perturbation amplitude $A = 0.01$, over $t\in[0,T]$, $T = 10$. The initial density is uniform, $\rho(\mathbf{x},0) = \rho_0$. Let us note that these initial data satisfy (C1), but not (C2): $\rho_2^0 = 0$, whereas $p_2^0/c_0^2$ has a maximum modulus of $5.2\times 10^{-3}$. By the energy argument of \Cref{sec:expansion}, this imbalance generates acoustic waves with a velocity amplitude of order $c_0\,\varepsilon\cdot 5.2\times10^{-3}$, i.e.\ at most about $0.12\%$ of the shear velocity $U_s$ for $\varepsilon \le 0.1$; in the density correction, the imbalance is of the same size as $\rho_2$ itself. In the reference solutions, it is damped quickly by the scheme: from $t\approx 0.6$ on, the reference density correction $\rho_2 = (\rho - \langle\rho\rangle)/\varepsilon^2$ agrees with $p_2/c_0^2$, computed from the reference velocity by \eqref{eq:poisson} on a $64\times64$ grid, to within $0.7\%$ in the relative $L^2$ norm at all three values of $\varepsilon$. Here, we subtract the discrete mean $\langle\rho\rangle$ rather than $\rho_0$, since the mean density of the reference solution at $\varepsilon = 0.001$ deviates from $\rho_0$ by up to $1.1\times10^{-7}$, which exceeds $\varepsilon^2|\rho_2|$; all errors of $\rho_2$ below are computed in the same way. Hence, the unprepared initial density does not affect the comparisons below. The AP-PINN, which computes $\rho_2 = p_2/c_0^2$ from $\mathbf{u}_0$ at all times (\Cref{sec:elliptic_closure}), represents the corresponding prepared solution.

The reference solutions are computed at $\varepsilon \in \{0.1, 0.01, 0.001\}$ with the IMEX finite-volume scheme of our previous work \cite{anandan_sema,anandan_apes} on a $256\times 256$ grid. They are transferred to the $N\times N$ grid of the networks by truncating their discrete Fourier transform to the wavenumbers resolved on that grid, which is free of aliasing for a band-limited field. Since the time steps of the IMEX scheme are adaptive, the stored snapshots lie close to, but not exactly at, integer times; we evaluate the networks at the time of each stored snapshot. Since $\mathbf{u}_0$ does not depend on $\varepsilon$, all methods are compared with the reference at $\varepsilon = 0.001$, which coincides with $\mathbf{u}_0$ up to $\mathcal{O}(10^{-5})$, unless stated otherwise.

\subsection{Methods}
\label{sec:kh_architecture}
We hard-constrain the part of the solution that is known analytically, namely the base flow: the leading-order velocity is
\begin{equation}
\label{eq:kh_base}
\mathbf{u}_0 = \Pi\big[U(y)\,\mathbf{e}_x + \mathcal{N}_\theta(\mathbf{x},t)\big] = U(y)\,\mathbf{e}_x + \Pi\big[\mathcal{N}_\theta(\mathbf{x},t)\big],
\end{equation}
since the shear flow $U(y)\,\mathbf{e}_x$ is divergence-free. All other parts of the architecture are as in \Cref{sec:architecture}. Where data are used, we add the data term
\begin{equation}
\label{eq:data_loss}
\mathcal{L}_{\text{data}} = \frac{1}{M}\sum_{m=1}^M \frac{1}{N^2}\sum_{i,j} \big| \mathbf{u}_0(\mathbf{x}_{ij}, t_m) - \mathbf{u}^{\text{ref}}_{\varepsilon_m}(\mathbf{x}_{ij}, t_m) \big|^2,
\end{equation}
where $\mathbf{x}_{ij}$ are the points of the $N\times N$ grid, with $M = 8$ snapshots: the stored snapshots nearest to $t\in\{0,2,4,6\}$ of each of the reference solutions at $\varepsilon_m \in \{0.1, 0.01\}$ (at $t_m = 0, 2.047, 3.913, 5.933$ and $t_m = 0, 2.048, 3.924, 5.953$, respectively). Let us note that $\mathbf{u}^{\text{ref}}_{\varepsilon}$ coincides with $\mathbf{u}_0$ only up to $\mathcal{O}(\varepsilon^2)$, so that the data term carries a consistency error of this order; the reference solution at $\varepsilon = 0.001$ is never used in training. We compare the following methods, all with the training parameters of \Cref{tab:hyperparameters}:
\begin{itemize}
\item[(a)] \emph{AP-PINN + data}: the physics loss $\mathcal{L}_{\text{phys}}$ of \eqref{eq:loss_phys}, with the initial velocity \eqref{eq:kh_ic}, plus $w_{\text{data}}\mathcal{L}_{\text{data}}$;
\item[(b)] \emph{data only}: the same projected network $\mathbf{u}_0 = \Pi[\mathcal{N}_\theta]$, without the hard-constrained base flow, trained on $\mathcal{L}_{\text{data}}$ alone, with the data weight fixed at its initial value. Only $\mathcal{N}_\theta$ is trained; the correction network $\mathcal{N}_\phi$ keeps its initial parameters, and its contribution $\varepsilon^2\mathbf{u}_2$ to the velocity at $\varepsilon = 0.001$ is below $10^{-6}$ in relative terms. The residuals are evaluated during training, but not optimised;
\item[(c)] \emph{V2 + data} and \emph{V3 + data}: the vanilla PINNs of \Cref{sec:tg_setup}, with the data term added; V3 is trained at $\varepsilon = 0.01$ with the data at $\varepsilon = 0.01$ only, and is compared with the reference at $\varepsilon = 0.01$;
\item[(d)] \emph{AP-PINN} and \emph{V2} trained on the residuals alone, without data.
\end{itemize}
We do not include V1, which already fails at $\varepsilon = 0.01$ on the Taylor--Green vortex (\Cref{sec:tg_vanilla}). We evaluate at the integer times $t = 1,\dots,10$, which fall into three groups: the times $t = 2,4,6$ near data snapshots; the times $t = 1,3,5$ between data snapshots, which test interpolation in time; and the times $t = 7,\dots,10$ after the last snapshot, which test extrapolation.

\subsection{Results}
\label{sec:kh_comparison}
\begin{figure}[h!]
\centering
\includegraphics[width=\textwidth]{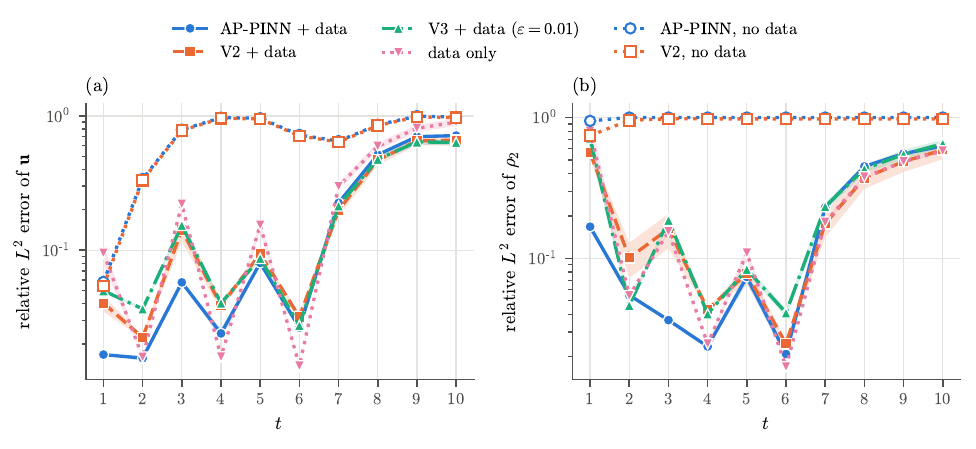}
\caption{Kelvin--Helmholtz instability: relative $L^2$ error of (a) the velocity and (b) the density correction $\rho_2$ against the IMEX reference at $\varepsilon = 0.001$ (V3 + data: at $\varepsilon = 0.01$) over time, mean over two seeds (lines) and range over the seeds (bands). The dotted vertical lines mark the data times $t = 2,4,6$ (data also at $t = 0$).}
\label{fig:kh_error_vs_t}
\end{figure}

\begin{figure}[h!]
\centering
\includegraphics[width=\textwidth]{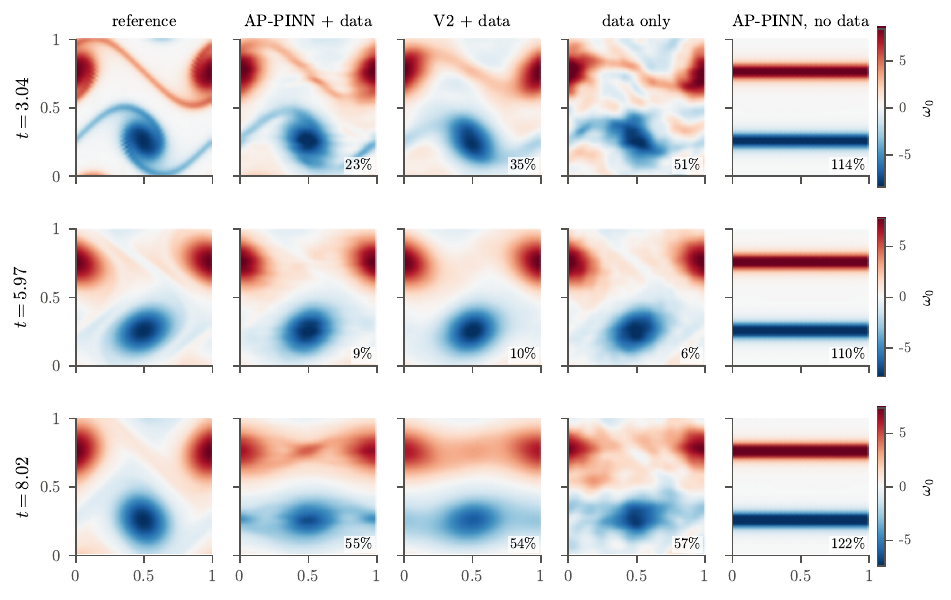}
\caption{Kelvin--Helmholtz instability: vorticity $\omega_0 = \operatorname{curl}\mathbf{u}_0$ of the IMEX reference at $\varepsilon=0.001$ and of the trained networks (seed 0) at a time between data snapshots ($t \approx 3$), near a data snapshot ($t\approx 6$) and after the last snapshot ($t\approx 8$), evaluated on a $64\times 64$ grid. The colour scale of each row is set by the reference. The number in each panel is the relative $L^2$ error of the vorticity.}
\label{fig:kh_vorticity}
\end{figure}

\Cref{tab:kh_comparison} and \Cref{fig:kh_error_vs_t} report the relative $L^2$ errors of the velocity, and \Cref{tab:kh_comparison_rho2} those of the density correction $\rho_2$; \Cref{fig:kh_vorticity} shows the vorticity at three times. We make the following observations.

\paragraph{Residuals alone do not reproduce the roll-up.} Without data, the AP-PINN and V2 give almost the same result: the velocity error grows from $5.4$--$5.8\%$ at $t=1$ to $96$--$97\%$ at $t=4$, and the error of $\rho_2$ is close to $100\%$ at all times $t\ge 2$. \Cref{fig:kh_vorticity} (right column) shows the reason: the trained network remains close to the unperturbed shear layer $U(y)\,\mathbf{e}_x$, which is itself a steady solution of the incompressible Euler equations. The instability grows from a perturbation of $2\%$ of the shear velocity, and a solution which neglects this perturbation has a small residual at all times; the final momentum residual of the AP-PINN without data is in fact smaller than with data ($2.6$--$3.1\times10^{-5}$ over the two seeds, compared with $1.0$--$1.1\times10^{-3}$ with data). We therefore regard this as a failure of the training, which finds a nearby low-residual solution, rather than of the formulation. Similar failure modes of PINNs for unstable and convection-dominated flows are reported in \cite{pinn_failure_2,wang_causality}.

\paragraph{Data improve all methods near the snapshots.} With data, all methods reproduce the velocity at the data times $t = 2, 4, 6$ with errors between $1.4\%$ and $4.0\%$. At $t = 4$ and $6$, the data-only network is the most accurate ($1.60\%$ and $1.37\%$), since it minimises the data term alone; at $t=2$, the AP-PINN + data and the data-only network are equally accurate ($1.57\%$ and $1.59\%$).

\begin{figure}[h!]
\centering
\includegraphics[width=0.98\textwidth]{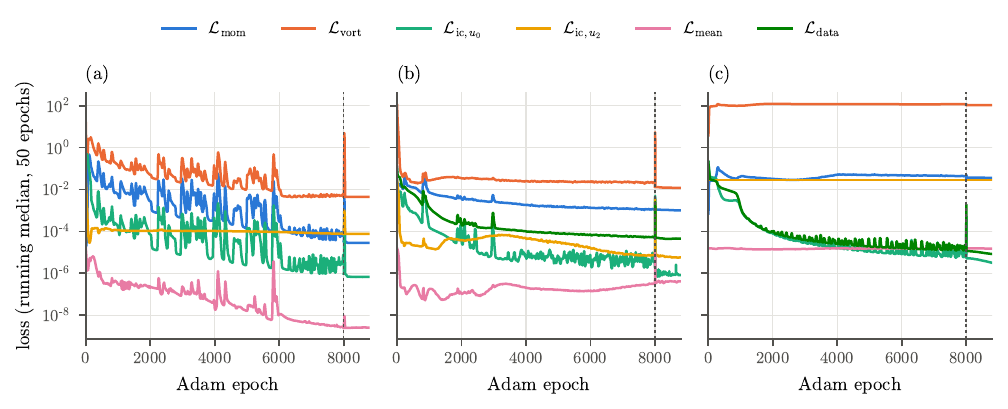}
\caption{Loss histories (seed 0): (a) AP-PINN for the Taylor--Green vortex; (b) AP-PINN + data and (c) data-only network for the Kelvin--Helmholtz instability. Adam epochs are shown as a running median over $50$ epochs, followed by the L-BFGS function evaluations (right of the dashed line, horizontal axis rescaled). For the data-only network, the residual losses are evaluated but not optimised.}
\label{fig:loss_histories}
\end{figure}

\paragraph{The AP-PINN interpolates most accurately between the snapshots.} At the intermediate times $t = 1, 3, 5$, the AP-PINN + data has the smallest velocity error of all methods, $1.67\%$, $5.76\%$ and $8.04\%$. At $t=1$ and $3$, this is smaller than the error of V2 + data and V3 + data by a factor of $2.4$ to $3.0$; at $t = 5$, the difference is small ($8.04\%$, compared with $9.41\%$ and $8.70\%$). This advantage over the vanilla PINNs is consistent with the exact divergence-free projection and the exact elliptic closure for $p_2$, which leave the networks only the solenoidal dynamics to learn. Compared with the data-only network, the error is smaller by a factor of $5.7$, $3.8$ and $1.9$ at $t = 1,3,5$. The same holds for the density correction (\Cref{tab:kh_comparison_rho2}): at $t = 1,3,5$, the AP-PINN + data has the smallest error of $\rho_2$. Let us note that the errors of $\rho_2$ at $t=1$ are large for all methods, at least $16.8\%$. Since $(\mathbf{u}_0\cdot\nabla_x)\mathbf{u}_0 = \mathbf{0}$ for a parallel shear flow, $p_2$ and $\rho_2$ are generated by the perturbation alone, which is still small at $t = 1$. The data-only network fits the snapshots, but not the dynamics between them: its momentum residual at the end of training is $36$ to $48$ times larger than that of the AP-PINN + data (\Cref{fig:loss_histories}), and its vorticity at $t = 3$ shows spurious small-scale structures (\Cref{fig:kh_vorticity}).

\paragraph{No method extrapolates reliably beyond the last snapshot.} After $t = 6$, the errors of all methods with data grow quickly, to $47$--$59\%$ at $t = 8$ and $64$--$90\%$ at $t = 10$, and the AP-PINN is not more accurate than the vanilla PINNs there. \Cref{fig:kh_vorticity} shows that, at $t = 8$, the methods with data have smeared the vortices along the shear layers. Hence, in this setting, the residual losses constrain the solution between data snapshots, but they do not determine its evolution beyond them. With networks with about five times as many parameters, the error of the AP-PINN + data after the last snapshot is reduced considerably, but remains above $30\%$ at $t = 8$ and $10$, whereas the errors of V2~+~data and V3~+~data are not reduced (\Cref{sec:convergence}, \Cref{tab:kh_large}).

\begin{table}[h!]
\centering
\small
\setlength{\tabcolsep}{4pt}
\begin{tabular}{@{}lrrrrrrrrrr@{}}
\toprule
method & $t=1$ & $t=2$$^\ast$ & $t=3$ & $t=4$$^\ast$ & $t=5$ & $t=6$$^\ast$ & $t=7$ & $t=8$ & $t=9$ & $t=10$ \\
\midrule
AP-PINN + data & \textbf{1.67} & \textbf{1.57} & \textbf{5.76} & 2.40 & \textbf{8.04} & 2.65 & 22.5 & 51.4 & 70.1 & 71.4 \\
V2 + data & 4.03 & 2.23 & 14.1 & 3.87 & 9.41 & 3.18 & \textbf{19.8} & \textbf{46.9} & 65.1 & 65.9 \\
V3 + data & 4.99 & 3.65 & 15.3 & 4.03 & 8.70 & 2.75 & 21.4 & 47.6 & \textbf{64.0} & \textbf{63.5} \\
data only & 9.49 & 1.59 & 22.0 & \textbf{1.60} & 15.4 & \textbf{1.37} & 29.8 & 59.3 & 80.9 & 89.8 \\
\addlinespace
AP-PINN, no data & 5.81 & 33.9 & 78.9 & 97.0 & 96.1 & 72.2 & 64.9 & 85.8 & 99.6 & 98.1 \\
V2, no data & 5.40 & 33.2 & 77.9 & 95.9 & 95.1 & 71.1 & 63.8 & 84.6 & 98.4 & 96.9 \\
\bottomrule
\end{tabular}
\caption{Kelvin--Helmholtz instability: relative $L^2$ error (in per cent) of the velocity $\mathbf{u}$ against the IMEX reference at $\varepsilon=0.001$ (V3 + data: at $\varepsilon=0.01$, the Mach number it is trained at), mean over two seeds. Times marked $^\ast$ lie within $0.04$ of a data snapshot (at $\varepsilon=0.1$ and $0.01$) of the methods with data; the smallest error among the four methods with data is in bold.}
\label{tab:kh_comparison}
\end{table}

\begin{table}[h!]
\centering
\small
\setlength{\tabcolsep}{4pt}
\begin{tabular}{@{}lrrrrrrrrrr@{}}
\toprule
method & $t=1$ & $t=2$$^\ast$ & $t=3$ & $t=4$$^\ast$ & $t=5$ & $t=6$$^\ast$ & $t=7$ & $t=8$ & $t=9$ & $t=10$ \\
\midrule
AP-PINN + data & \textbf{16.8} & 5.48 & \textbf{3.64} & \textbf{2.37} & \textbf{7.38} & 2.10 & 23.0 & 44.9 & 55.4 & 62.7 \\
V2 + data & 56.3 & 10.1 & 16.2 & 4.33 & 7.80 & 2.47 & \textbf{17.6} & \textbf{37.2} & 48.7 & 58.9 \\
V3 + data & 71.4 & \textbf{4.63} & 18.7 & 4.03 & 8.35 & 4.10 & 23.3 & 43.1 & 54.8 & 65.1 \\
data only & 79.8 & 5.42 & 15.5 & 2.47 & 10.9 & \textbf{1.70} & 18.0 & 37.8 & \textbf{48.7} & \textbf{57.9} \\
\addlinespace
AP-PINN, no data & 94.6 & 100.0 & 100.0 & 100.0 & 100.0 & 100.0 & 100.0 & 100.0 & 100.0 & 100.0 \\
V2, no data & 74.4 & 95.5 & 97.9 & 97.9 & 97.8 & 97.7 & 97.5 & 97.6 & 97.5 & 97.4 \\
\bottomrule
\end{tabular}
\caption{Kelvin--Helmholtz instability: relative $L^2$ error (in per cent) of the density correction $\rho_2$ against the IMEX reference at $\varepsilon=0.001$ (V3 + data: at $\varepsilon=0.01$, the Mach number it is trained at), mean over two seeds. Times marked $^\ast$ lie within $0.04$ of a data snapshot (at $\varepsilon=0.1$ and $0.01$) of the methods with data; the smallest error among the four methods with data is in bold.}
\label{tab:kh_comparison_rho2}
\end{table}

\subsection{Validation of the asymptotic-preserving property}
\label{sec:kh-ap-validation}
As in \Cref{sec:tg}, we reconstruct the compressible fields $(\rho,\mathbf{u},p)$ from one trained AP-PINN + data at several values of $\varepsilon$ and report $\max_{\mathbf{x}}|\operatorname{div}_x\mathbf{u}_\varepsilon(\mathbf{x},t)|/\varepsilon^2$ in \Cref{tab:kh_ap_validation}. As predicted by \Cref{prop:ap}, the ratio is independent of $\varepsilon$ in all reported digits, from $\varepsilon = 0.001$ to $\varepsilon = 0.8$. For V2 + data, in contrast, the ratio is of order $10^{4}$ to $10^{5}$ at $\varepsilon = 0.001$ (see the caption of \Cref{tab:kh_ap_validation}), since its divergence is controlled only by the penalty term. Let us note that \Cref{prop:ap} is a structural property, which holds for any trained network; the accuracy of the reconstruction is controlled by the training residuals (\Cref{prop:consistency}) and has been assessed above against the reference solutions.

\begin{table}[h!]
\centering
\small
\begin{tabular}{@{}lrrrrr@{}}
\toprule
$t$ & $\varepsilon=0.001$ & $\varepsilon=0.01$ & $\varepsilon=0.1$ & $\varepsilon=0.5$ & $\varepsilon=0.8$ \\
\midrule
2 & 0.2067 & 0.2067 & 0.2067 & 0.2067 & 0.2067 \\
6 & 0.1823 & 0.1823 & 0.1823 & 0.1823 & 0.1823 \\
10 & 0.0938 & 0.0938 & 0.0938 & 0.0938 & 0.0938 \\
\bottomrule
\end{tabular}
\caption{Kelvin--Helmholtz instability: $\max_{\mathbf{x}}|\operatorname{div}_x \mathbf{u}_\varepsilon(\mathbf{x},t)|/\varepsilon^2$ of the AP-PINN + data (one trained network, evaluated at each $\varepsilon$; mean over two seeds). For comparison, V2 + data gives $1.57\times 10^{5}$, $3.86\times 10^{4}$, $5.23\times 10^{4}$ at $\varepsilon=0.001$ and $t=2,6,10$.}
\label{tab:kh_ap_validation}
\end{table}

\section{Sensitivity study}
\label{sec:convergence}

\begin{figure}[h!]
\centering
\includegraphics[width=\textwidth]{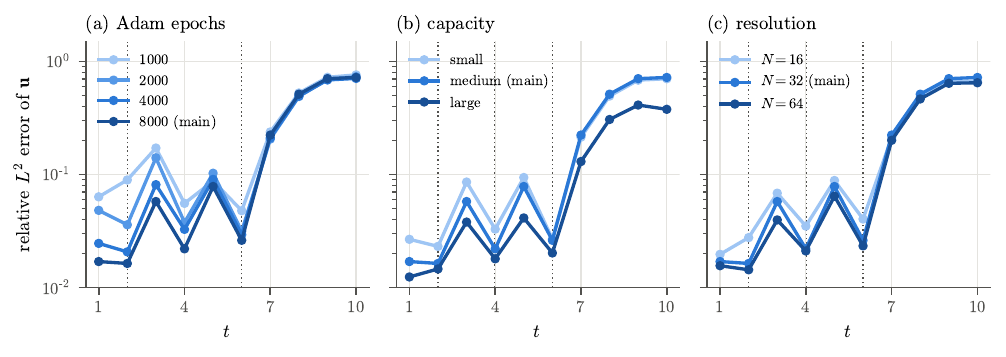}
\caption{Kelvin--Helmholtz instability, AP-PINN + data (seed 0): relative $L^2$ error of the velocity against the IMEX reference at $\varepsilon = 0.001$ over time, varying (a) the number of Adam epochs, (b) the network capacity and (c) the collocation resolution $N$; darker lines correspond to larger values. The dotted vertical lines mark the data times $t = 2,4,6$ (data also at $t = 0$).}
\label{fig:kh_sensitivity}
\end{figure}

In this section, we study how the accuracy of the AP-PINN + data of \Cref{sec:kh} depends on the number of Adam epochs, on the network capacity and on the collocation resolution $N$. We vary one of the three quantities at a time and keep the other two at the values of the main runs (\Cref{tab:hyperparameters}). Since a training residual is not comparable between different resolutions, we report the error against the IMEX reference at $\varepsilon = 0.001$, and we evaluate every run on the same $64\times 64$ grid. Owing to the cost of the largest runs, each setting is trained once (seed 0); for the large networks, we add a second seed at the end of this section. For the main configuration, the two seeds of \Cref{sec:kh} differ by less than $0.5$ percentage points up to $t = 8$ and by $1.7$ percentage points at $t = 10$; we regard differences of this size as not significant. The results are reported in \Cref{tab:kh_convergence} and \Cref{fig:kh_sensitivity}.

\begin{table}[h!]
\centering
\small
\setlength{\tabcolsep}{4pt}
\begin{tabular}{@{}llrrrrrrr@{}}
\toprule
study & setting & parameters & time (min) & $t=1$ & $t=3$ & $t=5$ & $t=8$ & $t=10$ \\
\midrule
main run & 8000, $64\times4$ / $24\times2$, $N=32$ & 14\,844 & 67 & 1.70 & 5.77 & 7.84 & 51.4 & 72.2 \\
\addlinespace
epochs & 1000 & 14\,844 & 9 & 6.35 & 17.1 & 8.77 & 52.6 & 76.1 \\
epochs & 2000 & 14\,844 & 19 & 4.82 & 14.1 & 10.3 & 49.0 & 73.3 \\
epochs & 4000 & 14\,844 & 35 & 2.46 & 8.14 & 9.06 & 49.4 & 70.8 \\
\addlinespace
capacity & small: $32\times3$ / $16\times2$ & 3\,348 & 38 & 2.67 & 8.58 & 9.41 & 49.4 & 70.4 \\
capacity & large: $128\times5$ / $32\times3$ & 71\,364 & 180 & 1.24 & 3.80 & 4.13 & 30.7 & 37.7 \\
\addlinespace
resolution & $N=16$ & 14\,844 & 25 & 1.97 & 6.84 & 8.86 & 48.3 & 67.0 \\
resolution & $N=64$ & 14\,844 & 260 & 1.56 & 3.97 & 6.43 & 46.6 & 64.8 \\
\bottomrule
\end{tabular}
\caption{Kelvin--Helmholtz instability, AP-PINN + data, one seed (seed 0): relative $L^2$ error (in per cent) of the velocity against the IMEX reference at $\varepsilon=0.001$, varying one of the number of Adam epochs, the network capacity ($\mathcal{N}_\theta$ / $\mathcal{N}_\phi$, width $\times$ hidden layers) and the collocation resolution $N$ at a time. All runs are evaluated on the same $64\times 64$ grid. The times $t=1,3,5$ lie between data snapshots and $t=8,10$ after the last snapshot.}
\label{tab:kh_convergence}
\end{table}

We make the following observations.
\begin{itemize}
\item \emph{Epochs.} Between the data snapshots, the error decreases with the number of epochs: at $t = 3$, from $17.1\%$ after $1000$ epochs to $8.14\%$ after $4000$ and $5.77\%$ after $8000$ epochs. At $t = 5$, the error does not decrease monotonically and stays between $7.8\%$ and $10.3\%$. After the last snapshot, the number of epochs has almost no influence: at $t = 10$, the error lies between $70.8\%$ and $76.1\%$ for all four runs.
\item \emph{Capacity.} The small networks, with $3\,348$ parameters, are less accurate between the snapshots than the main networks ($8.58\%$ and $9.41\%$ at $t = 3$ and $5$, compared with $5.77\%$ and $7.84\%$), and equally inaccurate after the last snapshot. The large networks, with $71\,364$ parameters, are the most accurate of all runs at every time shown. Between the snapshots, the error at $t = 3$ and $5$ is $3.80\%$ and $4.13\%$. After the last snapshot, the error is $30.7\%$ at $t = 8$ and $37.7\%$ at $t = 10$, compared with $51.4\%$ and $72.2\%$ for the main networks; the error of $\rho_2$ at $t = 10$ drops from $63.9\%$ to $9.98\%$.
\item \emph{Resolution.} A finer collocation grid reduces the error between the snapshots, from $6.84\%$ ($N = 16$) to $5.77\%$ ($N = 32$) and $3.97\%$ ($N = 64$) at $t = 3$. After the last snapshot, the resolution has no consistent effect: at $t = 10$, the error is $67.0\%$, $72.2\%$ and $64.8\%$ for $N = 16$, $32$ and $64$.
\end{itemize}
Hence, within the training budgets considered, more epochs and a finer collocation grid mainly improve the solution between the data snapshots, whereas the network capacity also determines the accuracy after the last snapshot. The training time grows with both: the run with the large networks took $180$ minutes and the run with $N = 64$ took $260$ minutes, compared with $67$ minutes for the main configuration.

\paragraph{Larger networks for all methods.} Since, of the three quantities, only the network capacity markedly affects the accuracy after the last snapshot, we have trained a second seed of the AP-PINN~+~data with the large networks, and V2~+~data and V3~+~data with networks of the same size ($128\times5$, $68\,739$ parameters, one seed each). All other settings are those of \Cref{sec:kh}. \Cref{tab:kh_large} compares these runs with the main runs, evaluated, as in \Cref{sec:kh}, on the $N\times N$ grid of the networks with $N = 32$; for the first seed, the errors on this grid and on the $64\times64$ grid of \Cref{tab:kh_convergence} differ by less than $0.02$ percentage points. The second seed confirms the improvement of the AP-PINN~+~data: the velocity error after the last snapshot is $36.5\%$ at $t = 8$ and $47.2\%$ at $t = 10$, compared with $30.7\%$ and $37.7\%$ for the first seed, and the mean of the two seeds, $33.6\%$ and $42.5\%$, is clearly smaller than that of the main runs, $51.4\%$ and $71.4\%$. The two seeds differ by $9.4$ percentage points at $t = 10$, considerably more than the $1.7$ percentage points of the main networks, but this difference is small compared with the reduction of the mean error. The vanilla PINNs do not benefit in the same way. With the larger networks, the error of V2~+~data at $t = 8$ and $10$ is $51.3\%$ and $72.1\%$, and that of V3~+~data is $50.2\%$ and $68.8\%$, which is slightly larger than the errors of both main runs. Between the snapshots, the larger networks reduce some of the errors of the vanilla PINNs, for instance from $14.1\%$ to $7.18\%$ at $t = 3$ for V2~+~data, but the AP-PINN~+~data with the large networks remains the most accurate at $t = 1, 3, 5$. The training of one large AP-PINN run took $173$ to $180$ minutes, compared with $85$ and $95$ minutes for the large V2 and V3 runs.

\begin{table}[h!]
\centering
\small
\setlength{\tabcolsep}{4pt}
\begin{tabular}{@{}llrrrrrrrr@{}}
\toprule
method & networks & parameters & runs & $t=1$ & $t=3$ & $t=5$ & $t=8$ & $t=10$ & $\rho_2$, $t=10$ \\
\midrule
AP-PINN + data & main & 14\,844 & 2 & 1.67 & 5.76 & 8.04 & 51.4 & 71.4 & 62.7 \\
 & large & 71\,364 & 2 & 1.34 & 3.88 & 4.69 & 33.6 & 42.5 & 15.6 \\
\addlinespace
V2 + data & main & 13\,827 & 2 & 4.03 & 14.1 & 9.41 & 46.9 & 65.9 & 58.9 \\
 & large & 68\,739 & 1 & 4.30 & 7.18 & 10.9 & 51.3 & 72.1 & 69.3 \\
\addlinespace
V3 + data & main & 13\,827 & 2 & 4.99 & 15.3 & 8.70 & 47.6 & 63.5 & 65.1 \\
 & large & 68\,739 & 1 & 2.38 & 11.4 & 8.65 & 50.2 & 68.8 & 65.4 \\
\bottomrule
\end{tabular}
\caption{Kelvin--Helmholtz instability, methods with data at the network sizes of \Cref{sec:kh} (main) and with about five times as many parameters (large: $128\times5$ for $\mathcal{N}_\theta$ and the vanilla network, $32\times3$ for $\mathcal{N}_\phi$): relative $L^2$ error (in per cent) of the velocity, and of $\rho_2$ at $t=10$, against the IMEX reference at $\varepsilon=0.001$ (V3 + data: at $\varepsilon=0.01$, the Mach number it is trained at), evaluated on the $32\times32$ grid and averaged over the runs listed. The times $t=1,3,5$ lie between data snapshots and $t=8,10$ after the last snapshot.}
\label{tab:kh_large}
\end{table}

Hence, in these runs, the improvement after the last snapshot that comes with larger networks is specific to the AP-PINN. A possible explanation is that the exact projection and the exact elliptic closure leave the network only the solenoidal dynamics to represent, so that the additional capacity is spent on these dynamics. Let us note that the large vanilla PINNs were trained with one seed each, and that the remaining sensitivity results rest on one seed per setting. Even with the large networks, the error of the AP-PINN~+~data after the last snapshot remains above $30\%$ at $t = 8$ and $10$.

\section{Conclusion}
\label{sec:conclusion}

In this paper, we have proposed an asymptotic-preserving PINN for the barotropic Euler equations in the weakly compressible regime. The architecture follows the low Mach number expansion: the leading-order velocity is projected exactly onto divergence-free fields, the pressure and density corrections and the curl-free part of the velocity correction are computed by spectral elliptic solves, and only the solenoidal part of the velocity correction is learned, from a vorticity closure and an equation for its mean. Hence, the training loss does not depend on the Mach number, one trained network gives the solution at every $\varepsilon$, and $\operatorname{div}_x\mathbf{u}_\varepsilon/\varepsilon^2$ is independent of $\varepsilon$ for any trained network (\Cref{prop:ap}); the residuals of the compressible equations are controlled by the training residuals (\Cref{prop:consistency}). The construction uses the periodic setting, in which the projection and the elliptic problems are solved exactly by the fast Fourier transform, and well-prepared initial data, for which the expansion of \Cref{sec:model} holds.

On the Taylor--Green vortex, the AP-PINN reproduces the closed-form solution with velocity errors between $0.12\%$ at $t=0$ and $1.03\%$ at $t=10$ (mean over three seeds), and the divergence of the compressible correction with a deviation of about $1\%$, with the same accuracy for all $\varepsilon\le 0.1$. Vanilla PINNs of the compressible equations have to be retrained for each $\varepsilon$ and fail as $\varepsilon$ decreases, with velocity errors of $47\%$ (V1, $\varepsilon = 0.01$) and $12.5\%$ (V3, $\varepsilon = 0.001$). An incompressible PINN is more accurate for the leading-order velocity of this steady flow, but its divergence does not scale with $\varepsilon^2$. On the Kelvin--Helmholtz instability, physics-informed training alone converges to the unperturbed shear layer, both for the AP-PINN and for an incompressible PINN; this steady solution has a small residual, but misses the instability. With four reference snapshots at each of two Mach numbers as data, the AP-PINN gives the smallest errors between the snapshots, with velocity errors of $1.7$--$8.0\%$ compared with $4.0$--$15.3\%$ for vanilla PINNs trained on the same data and $9.5$--$22.0\%$ for a network trained on the data alone. Beyond the last snapshot, the errors of all methods grow quickly. The sensitivity study of \Cref{sec:convergence} indicates that the network capacity, rather than the number of epochs or the collocation resolution, limits the accuracy there: with networks with about five times as many parameters, the mean velocity error of the AP-PINN + data at $t = 10$ over two seeds is reduced from $71.4\%$ to $42.5\%$, whereas the errors of the vanilla PINNs with networks of about the same size are not reduced there.

These results suggest the following principle for physics-informed networks in singular limits: the structure which is known exactly, here the divergence constraint, the elliptic closure and the equation of state, should be built into the architecture, so that the asymptotic behaviour does not depend on how well the network is trained, while the remaining dynamics are learned. Whether these dynamics can be learned from the residuals alone depends on the problem; for the unstable flow considered here, data were needed.


\section*{Funding}
The computations for the project were performed by using the consumables purchased under the Prime Minister's Research Fellowship/grant PM/MHRD-19-17567.03 by the Ministry of Education, Government of India. \\
Megala Anandan was funded by the Gutenberg Research College University Mainz.

\section*{Declaration of competing interest}
The author declares no known competing financial interests or personal relationships that could have appeared to influence the work reported in this paper.

\section*{CRediT authorship contribution statement}
\textbf{Megala Anandan:} Conceptualization, Methodology, Software, Validation, Formal analysis, Investigation, Data curation, Writing -- original draft, Writing -- review \& editing, Visualization.

\section*{Data availability}
Data will be made available on request.


\section*{Declaration of generative AI and AI-assisted technologies in the manuscript preparation process}
During the preparation of this work, the author used Claude (Anthropic) to assist in writing and testing the code, and in drafting and editing the text. After using this tool, the author reviewed and edited the content as needed and takes full responsibility for the content of the published article.

\bibliographystyle{abbrv}

\end{document}